# High-Temperature Detection of Environmentally Hazardous Sulfur Dioxide ($SO_2$) Using $MgMoO_4$ and $NiWO_4$ Chemiresistive Microsensors: Surface Chemical States and Microstructural Reconstruction

**Engin Ciftyürek* and Edward M. Sabolsky**

Department of Mechanical, Materials and Aerospace Engineering, Benjamin M. Statler College of Engineering and Mineral Resources, West Virginia University (WVU), Morgantown, WV 26506, USA.

***** Correspondence**:** engin.ciftyuerek@hhu.de

# Abstract

Miniaturized sulfur dioxide ($SO_2$) sensors operating at high temperature require coordinated control of electrode architecture, sensing-layer integration, and reactive oxide interfaces. This study compares magnesium molybdate ($MgMoO_4$) and nickel tungstate ($NiWO_4$) chemiresistive microsensors at 600 °C. $MgMoO_4$ was obtained through hydrothermal precursor synthesis followed by thermal processing. Optical lithography and sputtering defined platinum (Pt)-based interdigitated electrodes on alumina, with an active region of approximately 1.5 × 0.6 mm and 21.6 µm interfinger gaps. Sacrificial-mold microcasting through approximately 50 µm-deep molds positioned particulate oxide layers across the electrode fingers. X-ray diffraction (XRD) supported the crystalline phase assignments, while scanning electron microscopy (SEM), energy-dispersive X-ray spectroscopy (EDS), and X-ray photoelectron spectroscopy (XPS) characterized morphology, elemental distribution, and surface chemical states. Thirteen programmed exposures covered 500-2000 ppm $SO_2$ and durations of 7.5 s-20 min. in 1 vol% oxygen ($O_2$) balanced with nitrogen ($N_2$). Both materials exhibited concentration- and duration-dependent resistance decreases. $MgMoO_4$ showed progressive response development, whereas $NiWO_4$ exhibited rapid overshoot followed by relaxation during sustained exposure. For representative 2000 ppm cycles, estimated times to first reach 90% of the end-of-exposure response were approximately 12 min for $MgMoO_4$ and 1 min for $NiWO_4$, with corresponding 90% recovery times of 15 and 12 min. $NiWO_4$ reached an approximately 8% resistance decrease before relaxing toward 6%. Post-test SEM revealed coarsening and grain necking in $MgMoO_4$, while SEM-EDS identified faceted secondary crystallites with localized Ni enrichment in $NiWO_4$. Ex situ XPS features were consistent with heterogeneous cation redox states. A Kröger-Vink framework links these observations to competing oxygen consumption and replenishment, cation charge redistribution, and interparticle transport. The findings connect microsensor integration with composition-dependent response dynamics and surface reconstruction, providing a design basis for high-temperature $SO_2$ monitoring.

# 1. Introduction

Reliable gas monitoring is essential for the high-temperature conversion of coal and biomass into synthesis gas and its subsequent processing. These environments combine elevated temperatures with combustible components, particularly hydrogen ($H_2$) and carbon monoxide (CO), and sulfur-containing contaminants that complicate materials selection and process operation [1]. Monitoring $H_2$ and CO provides information relevant to gas utilization, while sulfur detection supports gas-cleanup strategies and protection of downstream components. Hydrogen sulfide ($H_2S$) and sulfur dioxide ($SO_2$) are relevant to different chemical environments encountered across fuel conversion and sulfur-treatment processes; consequently, sensing performance must be evaluated in relation to the intended measurement atmosphere. Developing compact devices for these applications presents a coupled challenge involving chemical sensitivity, material stability, and high-temperature device integration [1–3].

Solid-state chemical sensors offer an attractive approach because gas–solid interactions can be converted directly into electrical signals using comparatively simple architectures [4–7]. In chemiresistive devices, an electrically active sensing layer bridges metallic electrodes on an insulating substrate. Gas exposure changes the layer resistance through surface adsorption, charge transfer, catalytic reactions, and, where relevant, changes in bulk defect populations [4,6,7]. The response therefore depends on both oxide reactivity and the conducting network connecting the electrodes. Grain dimensions, interparticle contacts, porosity, and layer thickness influence gas access and the extent to which surface reactions modulate charge transport [8–12]. Adsorption and charge-depletion models provide a basis for interpreting concentration-dependent responses [13], although the response–concentration relationship alone cannot uniquely identify the chemical pathway responsible for sensing.

Extending chemiresistive sensing to sustained high-temperature operation requires balancing surface reactivity with structural and chemical stability. Nanostructured oxides can provide substantial accessible surface area, but thermal exposure can promote coarsening and sintering, altering the pore network, intergranular contacts, and electrical baseline [8–10,14]. Chemical changes during gas exposure may further affect recovery and subsequent measurements. Spectroscopic investigations have examined oxide surfaces under operational conditions and the roles of adsorbed oxygen and oxygen vacancies in sensing [15,16]. Their work on porous ZnO also illustrates the combined influence of morphology and oxygen-related surface properties on $H_2S$ and $NO_2$ detection [17]. These studies support integrating electrical measurements with structural and surface characterization, while recognizing that characterization of the initial material alone cannot establish its chemical state during operation.

Material selection must also account for responses to accompanying gases. Eranna et al. [5] reviewed oxide sensing materials in relation to composition, physical form, target species, and operating temperature, while Aroutiounian [3] examined metal oxide sensors for $H_2$, $O_2$, and CO monitoring. These considerations are particularly relevant to sulfur detection in $H_2$/CO-containing environments, where a strong sulfur-gas response must ultimately be assessed alongside cross-sensitivity to combustible species. Established $SO_2$ studies illustrate the importance of compositional modification. Lee et al. investigated oxide-promoted $SnO_2$ thick films and demonstrated the influence of promoter chemistry on sensing and recovery [18], while related studies examined temperature-dependent adsorption and surface reactions [19–21]. Morris and Egdell investigated V-doped $TiO_2$, including its response to 1000 ppm $SO_2$ at 440 °C, and found favorable $SO_2$ sensitivity and discrimination relative to CO and $CH_4$ at low vanadium contents [22]. Together, these results motivate comparative assessment of oxide chemistry under consistent measurement conditions. Temperature and device configuration introduce additional dependencies. Shimizu et al. reported pronounced temperature dependence in $WO_3$-based $SO_2$ sensors, including changes in the direction of resistance variation and the effects of noble-metal loading [23]. Stankova et al. demonstrated the importance of doping and interdigitated-electrode geometry in $WO_3$ micro-hotplate sensors [24], while investigations of $V_2O_5/WO_3/TiO_2$ identified electrode selection as a significant contributor to the measured response [25]. Recent $SO_2$ research has extended these strategies through comparisons of metal oxide formulations [26], Cu-doped $SnO_2$ architectures [27], $ZnO/MoS_2$ heterojunctions [28], and $TiO_2$/reduced-graphene-oxide field-effect devices [29]. These approaches address distinct operating environments and transduction requirements. Their results establish useful design principles, but performance at room or moderate temperature does not establish compatibility with continuous operation at 600 °C.

Although the present investigation focuses on $SO_2$, $H_2S$ studies provide relevant evidence concerning sulfur-induced changes in oxide sensing materials. Resistance changes can involve oxygen exchange, adsorbed sulfur species, and chemical conversion of the sensing layer. Investigations of $WO_3$ have considered anion-exchange and sulfide-related processes [30], whereas surface-spectroscopic measurements identified oxygen-vacancy formation as the principal explanation under the conditions examined by Frühberger et al. [31]. Desorption measurements on $Cr_{2-\gamma}Ti_{\gamma}O_{3+x}$ further demonstrated the temperature dependence of sulfur-species removal [32]. More recent investigations of tungsten-based sensors [33] and $MoO_3$ nanoflakes [34] reinforce the importance of composition and reaction conditions, with the latter explicitly examining transitions between sulfidation and oxidation. Advances in composite design have also enabled room-temperature $H_2S$ detection using $MnO_2$-decorated $MoO_3$ nanobelts [35]. Zang et al. directly integrated flower-like $ZnO@ZnWO_4$ heterojunctions onto micro-hotplates and demonstrated $H_2S$ detection at 200 °C [36]. These studies extend the range of sulfur-sensing materials while emphasizing the need to distinguish low-temperature sensing performance from stability and reversibility at higher operating temperatures.

Recent studies have further connected nickel–tungsten oxide chemistry with sulfur detection and microsensor integration. Guo et al. developed metal–organic-framework-derived $NiWO_4$–NiO nanoflowers and compared their $H_2S$ response with that of NiO [37]. The composition containing 5% $NiWO_4$ exhibited the best response among the investigated materials at 120 °C. The authors associated the enhanced performance with porous morphology and heterojunction formation, supported by structural characterization and first-principles calculations. This study complements the investigation of dopant-induced electronic states in $NiWO_4$ [38] by demonstrating a separate approach based on coupling the tungstate with another oxide. Both approaches support examining how nickel-containing oxide chemistry and electronic transport contribute to sulfur response, while leaving their behavior at 600 °C to be established experimentally. At the device level, Chen and Zhang integrated a porous Ni–$WO_3/TiO_2$ composite onto a MEMS micro-hotplate for $H_2S$ detection [39]. Their device exhibited reported response and recovery times of 7 and 8 s, respectively, illustrating the potential for rapid detection when a multicomponent sensing layer is combined with a microfabricated platform. These results motivate consideration of sensing-layer integration alongside composition when interpreting microsensor performance.

Exposure history and regeneration are central to evaluating sulfur sensors. Chen et al. demonstrated that high-temperature $H_2S$ treatment can modify the subsequent gas response of metal oxides [40], showing that sulfur exposure may change the sensing material rather than simply produce a transient electrical signal. In an alternative transduction architecture, Lu et al. combined a Pd-containing sensing electrode with a high-temperature pulse to improve $SO_2$ detection and recovery in a YSZ-based mixed-potential sensor [41]. More recently, Chang et al. investigated $SrTiO_3$ sensing electrodes on YSZ and demonstrated $SO_2$ detection over 0.3–2.5 ppm at 400 °C [42]. Their comparison of electrode sintering temperatures showed that processing-dependent changes in particle size and porosity influenced sensing performance, with the electrode sintered at 950 °C providing the best performance under the investigated conditions. This result emphasizes the distinction between fabrication temperature and sensing temperature, as well as the importance of the resulting electrode microstructure. Alongside earlier high-temperature $SO_2$ and solid-electrolyte $H_2S$ devices [2,43], these results demonstrate the feasibility of elevated-temperature sulfur detection and the importance of controlling recovery. For chemiresistive microsensors, response magnitude, baseline restoration, and repeatability must consequently be considered together when identifying useful material–gas combinations. Ma et al. extended elevated-temperature $SO_2$ detection using a YSZ-based impedancemetric sensor with non-stoichiometric $La_xCuO_{4-\delta}$ sensing electrodes [44]. At 550 °C, the La-deficient composition exhibited higher phase-angle sensitivity than stoichiometric $La_2CuO_4$, which the authors attributed to changes in oxygen-vacancy concentration and surface reactivity. Together, these electrochemical studies support examining defect chemistry, microstructure, and environmental effects.

Molybdates and tungstates provide a useful compositional basis for addressing these effects. Earlier investigations of $MoO_3$-based films and composites showed that compositional modification can alter electrical resistance and gas-response characteristics [45-50], while iron molybdate-derived materials extended $H_2S$ sensing beyond conventional binary oxides [51]. More generally, cation selection and local bonding in mixed-metal oxides provide opportunities to modify electronic properties and gas–surface interactions [52,53]. Ciftyürek and Sabolsky previously investigated molybdenum- and tungsten-containing oxides for sulfur-species detection at 600-1000 °C [54]. Their subsequent work on MgO-modified $SrMoO_4$ microfibers demonstrated high-temperature hydrogen sensing through compositional and microstructural modification [55]. These investigations establish the materials foundation for examining how selected molybdates and tungstates perform when integrated into a common microsensor architecture. Recent research provides further motivation for examining the electronic structure of this materials family. Lee et al. investigated selective $H_2S$ detection in $NiWO_4$ through substitutional Cu and interstitial Li doping [38]. Their experimental and computational analysis associated the enhanced response with dopant-induced sub-gap electronic states, demonstrating that cation modification can substantially alter the sensing behavior of a tungstate host. This finding supports examining composition-dependent electronic and surface properties alongside morphology. These considerations motivate the present comparison of $MgMoO_4$ and $NiWO_4$. The pair enables comparison of Mo- and W-containing compositions within the Ni–Mg family, while extending the investigation across different cation chemistries and coordination environments. Interpretation must account for differences in crystal structure, phase constitution, and microstructure rather than attributing response differences solely to Mo/W substitution.

Integrating these oxides into microsensors requires metallic contacts that retain electrical continuity and adhesion throughout processing and thermal exposure. The stability of platinum-based films depends on electrode architecture, substrate interactions, and thermal history [56–58]. Previous work on high-temperature platinum electrodes [59], platinum–zirconium composites [60], and nano-derived resistive microsensors [61] provides a foundation for this integration. Subsequent advances include wafer-scale integration of sensing nanostructures [62], multiplexed ceramic MEMS arrays [63], and ceramic packaging for high-temperature thermal-conductivity sensors [64]. Recent Pt–Ta micro-hotplate research further demonstrates the influence of metallization composition on resistance drift [65], while Wöhrl et al. showed the importance of determining the temperature distribution across heated ceramic sensing platforms [66]. Together, these studies emphasize that reliable high-temperature sensing depends on the active oxide, electrical contacts, and thermal conditions of the complete device. Recent ceramic microfabrication research further supports the development of platforms compatible with demanding thermal processing. Samotaev et al. developed a laser-micromachined ceramic micro-hotplate for thermocatalytic gas sensors, designed to accommodate operations up to 900 °C [67]. Their approach addresses the relationship between supporting geometry, functional-material loading, and manufacturing compatibility. Although thermocatalytic detection differs from chemiresistive sensing, the study illustrates why miniaturization must be considered together with processing tolerance and sensing-layer integration. For the present oxide microsensors, these considerations motivate the use of a common ceramic architecture with high-temperature-compatible contacts, enabling the compositions to be compared within a consistent device configuration.

The present work addresses the need to understand how molybdate and tungstate composition influences $SO_2$ sensing when integrated into a common microsensor architecture operated at 600 °C. Magnesium molybdate ($MgMoO_4$) and nickel tungstate ($NiWO_4$), were selected to investigate the influence of cation chemistry, crystal structure, and metal-oxygen coordination on high-temperature sulfur dioxide ($SO_2$) sensing. Recent investigations of defect-engineered $NiWO_4$ have highlighted the importance of oxygen vacancies in modifying electronic conductivity and gas-surface reactivity, emphasizing the role of defect chemistry in chemiresistive sensing [68]. $NiWO_4$ adopts a monoclinic wolframite-type structure comprising distorted $NiO_6$ and $WO_6$ octahedra [69], whereas $MgMoO_4$ exhibits a monoclinic structure with space group *C2/m*, containing tetrahedrally coordinated $MoO_4$ units [70]. These distinct structural and chemical characteristics provide a basis for comparing their surface reactivity, oxygen-defect chemistry, electronic transport, and chemiresistive responses toward $SO_2$. The principal experimental objective is to determine how differences between these oxide compositions are reflected in resistance-response magnitude, concentration dependence, response and recovery kinetics, and electrical reversibility under identical conditions. Accordingly, both materials were integrated into a common microsensor architecture and evaluated at 600 °C in a controlled $O_2/N_2$ atmosphere. Their crystalline phase constitutions following synthesis were assessed experimentally using X-ray diffraction (XRD), complemented by morphological and surface-chemical characterization (SEM, EDS and XPS).

Mixed-metal oxides exhibit diverse electronic properties, making their suitability for chemiresistive sensing dependent on both chemical reactivity and the availability of gas-responsive conduction pathways [52, 71]. Transition-metal oxidation states and oxygen deficiency can modify oxide electronic structures, work functions, and defect-state populations, thereby influencing charge transfer between the sensing material and interacting gas species [72]. These considerations motivate the selection of $MgMoO_4$ and $NiWO_4$ as two chemically and structurally distinct oxide systems for investigating the relationship between surface oxygen exchange, cation-centered redox processes, and electrical transduction. Complementary scanning electron microscopy (SEM), energy-dispersive X-ray spectroscopy (EDS), and X-ray photoelectron spectroscopy (XPS) further enable the measured $SO_2$ responses to be interpreted in relation to thermally induced microstructural evolution, elemental redistribution, and changes in surface chemical states. Together, these investigations aim to establish material-dependent structure-property relationships relevant to the design of high-temperature $SO_2$ chemiresistive microsensors.

Sulfur uptake provides a particularly relevant criterion for this selection because interaction between sulfur-containing molecules and the sensing oxide is a prerequisite for the proposed gas–solid transduction processes. The sulfur-uptake comparison reproduced in the dissertation from Rodriguez’s analysis of mixed-metal oxides shows an increasing S K-edge/Mo LIII-edge intensity ratio in the sequence $MoO_3 < MgMoO_4 < FeMoO_4 < NiMoO_4$ [53,71]. This trend demonstrates that the accompanying cation can substantially influence sulfur incorporation under the investigated conditions and provides a chemical basis for exploring mixed-metal molybdates as sulfur-responsive materials. Although $FeMoO_4$ and $NiMoO_4$ are not included in the present material set, their behavior illustrates the compositional tunability of sulfur affinity and motivates investigating related effects in the selected tungstates. For microsensor development, the objective is to translate this affinity into measurable resistance changes while maintaining sufficient reversibility for repeated detection. Sulfur uptake therefore provides a foundation for material selection, complemented by electrical measurements that establish how the interaction is transduced and how effectively the sensing layer recovers under $SO_2$ exposure at 600 °C.

The high-temperature electrochemical behavior of $NiWO_4$-derived materials provides a further rationale for considering oxygen non-stoichiometry and coupled transport processes. Sabolsky et al. demonstrated the formation of a functional SOFC anode through reduction of $NiWO_4$ to a $Ni/WO_x$ cermet, highlighting the contribution of oxygen-deficient tungsten oxides to mixed ionic-electronic conduction [73]. This work establishes a connection between reduction, oxygen content, phase constitution, and electrical functionality in the Ni-W-O system. For the present microsensors, it motivates consideration of oxygen exchange, defect redistribution, and possible ionic contributions alongside electronic conduction at elevated temperature. Accordingly, the working hypothesis is that differences in sulfur affinity, coordination environment, and defect chemistry affect the balance between $SO_2$-induced resistance modulation and reversible recovery at 600 °C. These relationships are evaluated alongside phase constitution, surface composition, and sensing-layer morphology, with thermal coarsening and interparticle contacts also considered as factors governing the electrical response [8,9,14]. Integration into a common microsensor architecture provides consistent electrode geometry for examining these material-dependent effects and establishes the basis for the subsequent sensing-mechanism discussion.

The $MgMoO_4$ and $NiWO_4$ are integrated onto microfabricated ceramic platforms with high-temperature-compatible Pt-based electrodes [59] and an electrode region approximately 1500 µm × 600 µm in dimension. A common device architecture provides consistent electrode geometry for comparative measurements and establishes a practical route toward compact sensing elements. The contribution thus extends beyond powder screening to evaluating how structurally diverse molybdates and tungstates function as integrated chemiresistive microsensors at 600 °C. Electron microscopy (SEM-EDS), X-ray diffraction (XRD), and X-ray photoelectron spectroscopy (XPS) support interpretation of $SO_2$ response magnitude and direction, concentration dependence, response and recovery behavior, repeatability, and baseline stability. By connecting these measurements with material characteristics, the study seeks to identify promising compositions and the limitations governing their use in high-temperature $SO_2$ monitoring, thereby informing the development of compact sensors for fuel-conversion and sulfur-treatment processes.

# 2. Experimental Methods

## 2.1. Sensing materials

Magnesium molybdate was prepared using magnesium chloride hexahydrate ($MgCl_2 \cdot 6H_2O$; Alfa Aesar, ACS grade, 99.0–102.0%, CAS 7791-18-6) and sodium molybdate. Magnesium chloride hexahydrate (2.72 g) and sodium molybdate (3.22 g) were dissolved separately in 30 mL portions of deionized and decarbonized water. The solutions were combined under stirring, and ammonium hydroxide was added dropwise to adjust the pH to 11.5. The resulting mixture was transferred to a Teflon-lined autoclave and maintained at 160 °C for 12 h under autogenous pressure. Following cooling, the solid product was recovered and washed with deionized and decarbonized water. The powder was subsequently treated at 100 °C for 2 h before preparation of the sensing ink. The hydrothermal product was identified as magnesium molybdate monohydrate, $MgMoO_4 \cdot H_2O$. This precursor-phase assignment was distinguished from the phase constitution of the sensing layer after device fabrication and thermal treatment. The magnesium molybdate sensing composition is designated $MgMoO_4$ throughout the comparative sensor measurements. Commercial micron-sized nickel tungstate powder ($NiWO_4$; Alfa Aesar, 99.9%, CAS 14177-51-6) was used as the nickel tungstate sensing material. The powder was incorporated into the organic vehicle used for microcasting onto the patterned electrodes.

## 2.2. Ceramic substrates and high-temperature microelectrodes

High-temperature-compatible interdigitated electrodes were fabricated on polished polycrystalline alumina substrates using optical lithography and DC magnetron sputtering. The electrode architecture followed the previously developed platinum-zirconium approach for high-temperature chemical microsensors [54]. The substrates were cleaned sequentially in acetone and methanol, rinsed with deionized water, and dried with nitrogen. AZ 3300-F photoresist was spin-coated using a Laurell Technologies 400-series spin coater to obtain an approximately 3.5 µm-thick layer. The coated substrates were baked at 110 °C for 5 min, exposed through the electrode photomask using a Suss MicroTec MA6 mask aligner, and baked at 120 °C for 5 min. Development was performed in AZ 917 developer with ultrasonic assistance. A subsequent bake at 120 °C for 5 min strengthened the patterned resist before metallization. The electrode layers were deposited using a CVC 610 DC magnetron sputtering system. Two nominally 50 nm-thick Zr layers were deposited before the Pt layer. The first Zr layer was deposited at 100 W and 50 mTorr, and the second at 25 W and 150 mTorr. A nominally 425 nm-thick Pt layer was then deposited. The Zr-containing architecture provided adhesion and supported stabilization of the electrode microstructure during subsequent thermal processing. Following pattern formation and lift-off, the electrodes were annealed at 1200 °C for 1 h. The microsensor electrode region had a lateral dimension of approximately 600 µm.

## 2.3. Sensing-ink preparation and microsensor fabrication

The oxide sensing layers were deposited using a lost-mold microcasting process based on the previously developed ceramic microsensor fabrication approach [61]. A thick photoresist mold was aligned with the electrode pattern to control placement of the sensing ink and establish electrical contact between the oxide layer and the interdigitated electrodes. SU-8 25 photoresist was deposited onto the electrode-bearing substrate using a Laurell Technologies 400-series spin coater. The resist was soft-baked, exposed to ultraviolet radiation at 365 nm and an intensity of 10 mW $cm^{-2}$ for 5 s, and post-baked at 95 °C for 5 min. Development in SU-8 developer, with ultrasonic assistance followed by a deionized-water rinse, produced mold openings over the electrode region. The process provided mold thicknesses of approximately 50–100 µm. Sensing inks contained 70 wt% oxide powder dispersed in a terpineol/ethyl-cellulose-based vehicle (J2M 63/2; Johnson Matthey, UK). Each formulation was sonicated to disperse the particles before deposition. The inks were cast into the patterned openings using a DEK 248 screen printer, allowing controlled filling of the mold and bridging of the electrode fingers. The deposited layers had an approximate thickness of 50 µm before final thermal processing. The common microcasting and thermal-processing procedure was applied to the sensing compositions. The resulting oxide layers formed porous conducting networks across the electrodes.

## 2.4. SEM, XRD and XPS

Powder morphology and microsensor architecture were examined using a JEOL JSM-7600F scanning electron microscope. Powder measurements were used to assess particle morphology, characteristic dimensions, and agglomeration. Examination of the fabricated devices focused on sensing-layer coverage, porosity, interparticle contacts, and continuity across the electrode region. Energy-dispersive X-ray spectroscopy was performed using an Oxford INCA 350 system coupled to the SEM. Elemental analysis was used to assess the distribution of the constituent metals and identify compositional inhomogeneity within the spatial resolution of the measurement. Crystalline phases were examined using a PANalytical X’Pert Pro diffractometer (PW 3040 Pro) with Cu Kα radiation. Measurements were performed at room temperature using a scan rate of 2° $min^{-1}$. Diffraction patterns were compared with reference patterns to identify the principal phases and assess the presence of crystalline secondary phases. Surface composition and chemical states were investigated using a PHI 5000 VersaProbe X-ray photoelectron spectrometer following the previously reported procedure. Al $K_{\alpha}$ radiation with a photon energy of 1486.6 eV was used, with the source operated at 15 kV and 25 W. Survey spectra were acquired at a pass energy of 117.40 eV using an energy increment of 0.5 eV. High-resolution spectra of the relevant core levels were acquired at a pass energy of 23.50 eV using an energy increment of 0.05 eV. Before spectral acquisition, the surfaces were subjected to Ar-ion sputter cleaning at an accelerating voltage of 2 kV for 30 s. The analysis-chamber pressure was approximately $10^{-11}$ Torr. Binding energies were referenced following the convention reported in the earlier study: Au at 84.5 eV where available, or carbon at 284.5 eV.

## 2.5. Electrical measurements, gas-delivery system and $SO_2$ exposure protocol

Chemiresistive measurements were performed at 600 °C in a controlled-flow tube-furnace system. The microsensors were positioned within the furnace measurement zone, with a thermocouple located near the devices to monitor temperature. Platinum leads provided electrical connections through ceramic supports to the external measurement system. Resistance was measured in a two-terminal configuration using a Keithley 2700 multimeter/data-acquisition system. The instrument supplied a measurement current of approximately 5–10 µA, depending on the selected resistance range. A LabVIEW-based acquisition program recorded sensor resistance, temperature, and gas-flow conditions. Gas delivery was controlled using mass-flow controllers from Sierra Instruments. The total flow rate was maintained at 50 standard $cm^3$ $min^{-1}$ (sccm). The reference atmosphere consisted of 1 vol% $O_2$ balanced with $N_2$. $SO_2$ was introduced while maintaining the specified total flow and background oxygen concentration. Each device was equilibrated at 600 °C in the reference atmosphere before $SO_2$ exposure. $SO_2$ sensing measurements were performed at 600 °C on $MgMoO_4$ and $NiWO_4$, in a controlled $O_2/N_2$ background. The complete exposure protocol is schematically illustrated in **Figure 1.** Concentration-dependent behavior was evaluated using $SO_2$ concentrations of 500, 1000, and 2000 ppm. The measurement protocol comprised a total of 13 individual $SO_2$ exposures with systematically varied concentration and exposure duration. The principal concentration-dependent sequence consisted of 20 min exposures applied in the order 500, 1000, 2000, 1000, and 500 ppm, with 20 min in the reference atmosphere between consecutive exposures, thereby providing both increasing and decreasing concentration steps. This was followed by a shorter-duration sequence consisting of 5 min exposures at 500, 1000, 2000, 1000, and 500 ppm, separated by 20 min reference-atmosphere intervals, allowing the response to repeated concentration changes to be examined under more rapid cycling conditions. Finally, the sensor was subjected to 2000 ppm $SO_2$ exposures of 30, 15, and 7.5 s to evaluate its response to progressively shorter gas exposures. Following each $SO_2$ exposure, the sensor was returned to the reference atmosphere and the subsequent resistance recovery was monitored.

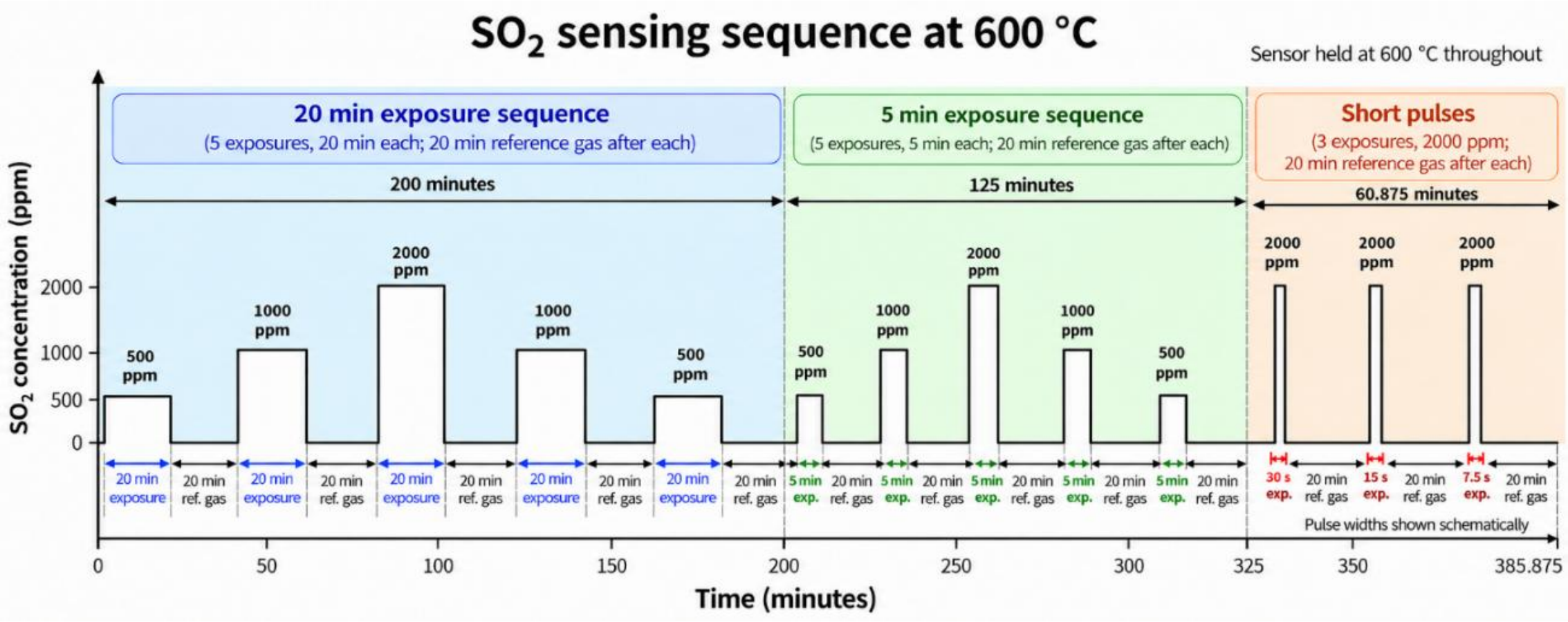

**Figure 1:** Schematic representation of the $SO_2$ sensing protocol employed at 600 °C. The first sequence consisted of five 20 min $SO_2$ exposures at 500, 1000, 2000, 1000, and 500 ppm, with 20 min in the reference $O_2/N_2$ atmosphere between consecutive exposures. This was followed by five 5 min exposures at 500, 1000, 2000, 1000, and 500 ppm, separated by 20 min reference-atmosphere intervals. Finally, the sensor was exposed to 2000 ppm $SO_2$ for progressively shorter durations of 30, 15, and 7.5 s.

The signed sensor response was expressed as the percentage change in resistance relative to the reference atmosphere:

$$S(\%) = [(R_{SO_2} - R_0)/R_0] \times 100$$

where $R_0$ is the resistance immediately before $SO_2$ exposure and $R_{SO_2}$ is the resistance during exposure at the specified concentration. Positive and negative values indicate increases and decreases in resistance, respectively. Response direction was retained when comparing the materials. The response time, $t_{90}$,response, was defined as the time required to reach 90% of the total resistance change following introduction of $SO_2$:

$$|R(t) - R_0| = 0.90\,|R_{SO_2} - R_0|$$

The recovery time, $t_{90}$,recovery, was defined as the time required to reverse 90% of the exposure-induced resistance change after restoring the reference atmosphere:

$$|R(t) - R_0| = 0.10\,|R_{SO_2} - R_0|$$

The electrical sensing behavior was subsequently considered together with the structural, morphological, and surface-chemical characteristics of the sensing materials to evaluate relationships between composition, microstructure, surface reactivity, and $SO_2$ response.

# 3. Results and Discussion

## 3.1. Microsensor architecture and sensing-layer morphology

The microsensors employ a planar chemiresistive architecture comprising an electrically insulating alumina substrate, patterned Pt-based interdigitated electrodes, and a particulate oxide sensing layer bridging adjacent electrode fingers (Figure 2). The active electrode region measures approximately 1.5 × 0.6 mm, with an interfinger gap of approximately 21.6 µm. The oxide layer extends across the interdigitated region, contacting the electrode fingers and forming conduction pathways between the two electrode polarities. Electrical connections are provided through exposed terminal pads, each approximately 0.5 mm long and 0.6 mm wide, positioned outside the sensing region. The enlarged plan view and cross-sectional schematic illustrate the relationship between the particulate layer, metallic contacts, and ceramic support. An optical photograph of the device on a U.S. dime provides a visual size comparison and shows an oxide-coated element beside an uncovered electrode pattern.

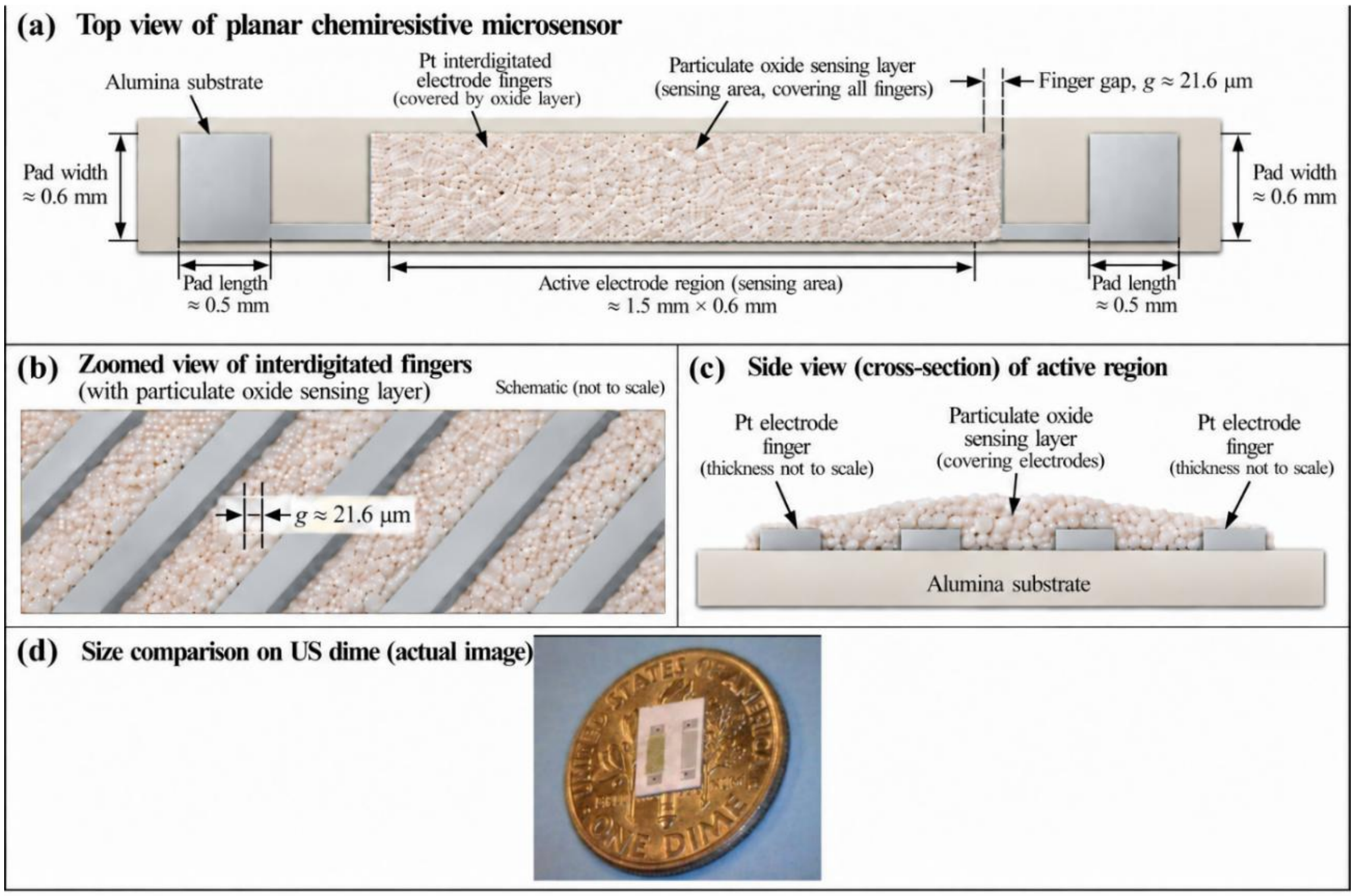

**Figure 2:** Architecture and dimensions of the planar chemiresistive microsensor. **(a)** Top-view schematic showing the alumina substrate, Pt-based interdigitated electrodes, particulate oxide sensing layer, and exposed electrical contact pads. The active electrode region is approximately 1.5 × 0.6 mm, and each contact pad is approximately 0.5 × 0.6 mm. **(b)** Enlarged schematic of adjacent electrode fingers and the intervening sensing material, indicating an interfinger gap of approximately 21.6 μm. **(c)** Schematic cross-section illustrating the oxide layer extending over and between the electrode fingers on alumina; electrode and sensing-layer thicknesses are not drawn to scale. **(d)** Optical photograph of the ceramic device on a U.S. dime for size comparison.

**Figure 3** presents SEM views of the microsensor architecture, a representative deposited sensing layer, and local edge regions. **Figure 3-a** shows the uncovered Pt-based interdigitated electrodes patterned on alumina. Two rectangular terminal pads connect to opposing comb-shaped electrodes with regularly spaced, interleaved fingers. The fingers exhibit clearly defined edges and remain visibly separated, with no obvious metallic bridging at the displayed magnification. **Figure 3-b** shows a spatially defined, approximately rectangular oxide-coated region. In the completed microsensors, the deposited oxide bridges neighboring electrode fingers to establish gas-responsive conduction pathways. The measured resistance therefore reflects charge transport through the particulate sensing layer, including interparticle junctions and oxide-electrode contacts. Maintaining a common electrode geometry provides a consistent basis for comparing $MgMoO_4$ and $NiWO_4$.

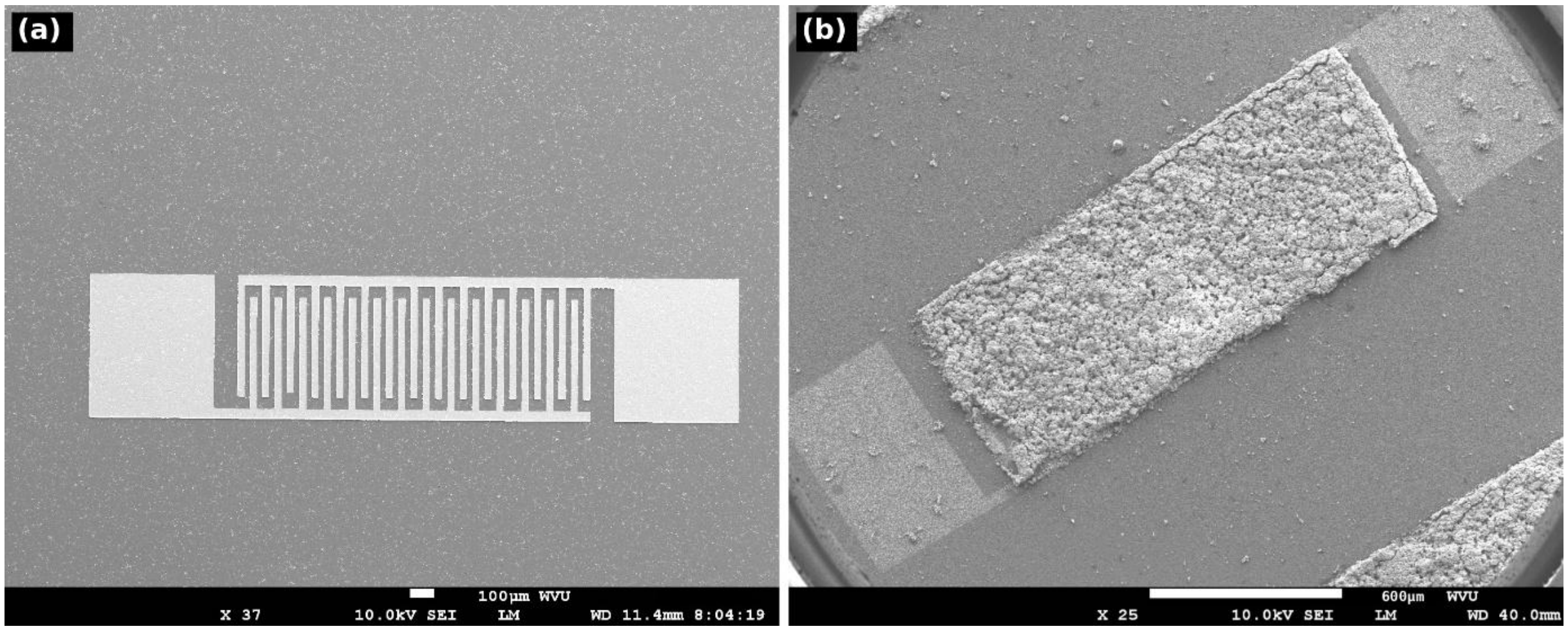

**Figure 3:** SEM characterization of the microsensor architecture and representative surface features. **(a)** Uncovered Pt-based interdigitated electrodes on alumina, showing two terminal pads and opposing arrays of interleaved fingers. **(b)** Approximately rectangular deposited oxide sensing layer with a rough, particulate surface.

The device architecture combines thermally compatible Pt-based metallization with sacrificial-mold microcasting [59-61]. Electrode formation and sensing-layer deposition are performed in separate fabrication stages. Photolithography, sputtering, and lift-off define the metallic contacts on the alumina substrate. Subsequently, SU8-25 negative photoresist (MicroChem) is spin-coated at a selected spin rate to obtain a mold depth of approximately 50 μm. As illustrated in **Figure 4**, mask-aligned UV exposure using an OAI UV Flood Exposure System, followed by development in SU8 developer, produces cavities aligned with the electrode regions. The particulate oxide sensing ink is cast into these cavities, and excess ink is removed from the mold surface. Subsequent thermal processing removes the sacrificial resist and organic ink constituents and sinters the oxide in contact with the electrodes and ceramic substrate. This approach controls the placement of the sensing compositions within a common device architecture. The approximately 50 μm mold depth defines the initial casting thickness; the final sensing-layer thickness depends on drying and sintering shrinkage.

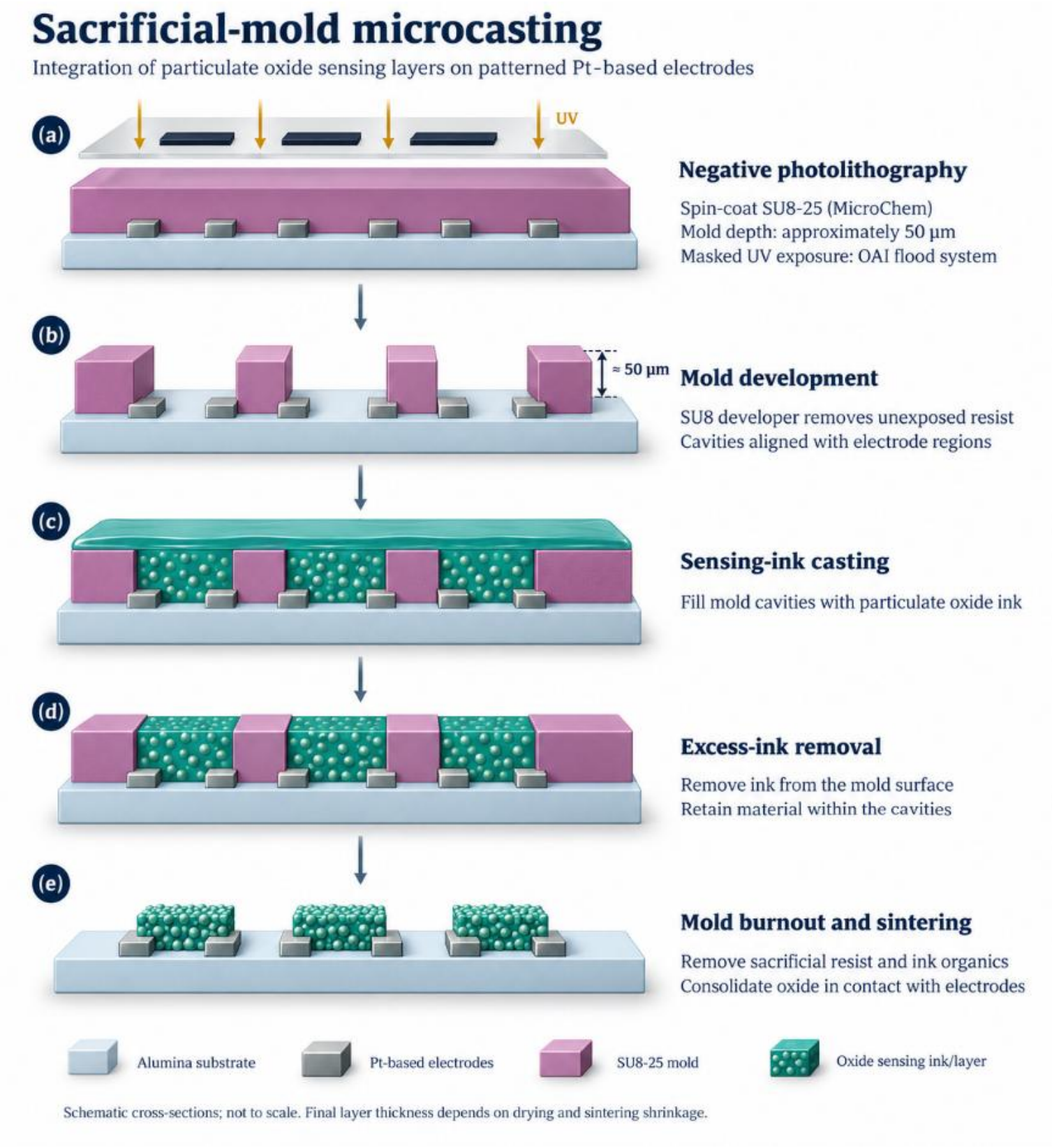

**Figure 4:** Schematic sequence for sensing-layer fabrication by sacrificial-mold microcasting: **(a)** SU8-25 coating and masked UV exposure; **(b)** development of cavities aligned with the electrode regions; **(c)** casting of particulate oxide ink; **(d)** removal of excess ink; and **(e)** thermal burnout of the mold and organic constituents, followed by oxide sintering. Cross-sections are schematic and not drawn to scale.

**Figure 5-a** presents an optical overview of patterned sensing elements on a common alumina substrate. Each oxide layer occupies an elongated, approximately rectangular region between exposed Pt-based terminal pads. The deposited layers cover the central electrode regions while leaving the pads accessible for electrical connection. Variations in surface texture and localized fissure-like features are visible, particularly in the leftmost element. These observations demonstrate spatially defined sensing-layer placement. **Figure 5-b** shows representative $MgMoO_4$ and $NiWO_4$ sensing layers side by side. Both deposits retain an elongated footprint and exhibit granular surfaces separated by visible depressions and interaggregate spaces. Larger surface aggregates are apparent in portions of the right-hand deposit, whereas fissure-like morphology are particularly evident near the upper and lateral edges of the left-hand deposit. Each active sensing region has nominal dimensions of 1500 μm × 600 μm, corresponding to an area of 0.90 $mm^2$, excluding the contact pads

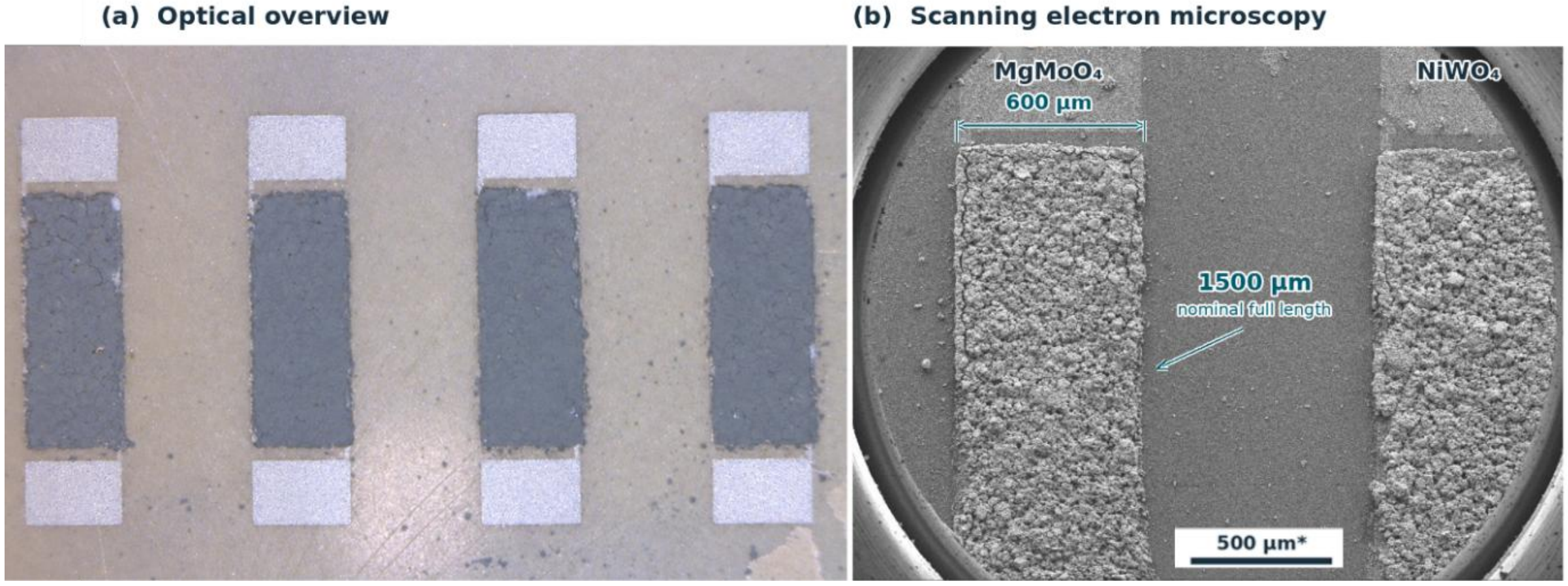

**Figure 5:** Optical and scanning electron microscopy (SEM) overview of oxide sensing layers integrated onto alumina microsensor platforms. **(a)** Four patterned sensing elements with oxide-covered active regions between exposed platinum-based contact pads. **(b)** $MgMoO_4$ (left) and $NiWO_4$ (right) sensing layers showing granular textures, particle aggregates, and defined lateral boundaries.

The particulate morphology provides exposed surfaces and pathways for gas access, while contacts between particles and aggregates contribute to electrical transport across the electrode gaps. Together, the optical and SEM observations establish the patterned device configuration and the morphological characters of the sensing layers. Detailed material-specific comparisons are presented in the following sections using higher-magnification SEM and EDS measurements where available, complemented by XRD and XPS analyses of structural and surface-chemical characteristics. These results provide the basis for relating differences in morphology, composition, and interparticle connectivity to the subsequent $SO_2$ responses at 600 °C.

## 3.2. Crystal Structure, Phase Composition, and Material-Specific Morphology

### 3.2.1 $MgMoO_4$

The corresponding SEM micrograph in **Figure 6-a** reveals a strongly anisotropic morphology composed predominantly of elongated plate- and blade-like crystallites that assemble into loosely packed, overlapping bundles. Individual crystallites extend over several micrometres in length while generally remaining submicrometre to approximately micrometre scale in transverse dimension. Rather than forming a dense continuous structure, the crystallites intersect, stack, and bundle together, producing an open hierarchical microstructure containing numerous intercrystallite spaces. Finer particulates are additionally distributed across the surfaces and edges of the larger crystallites, with localized agglomerates particularly evident at crystallite junctions. The bundled architecture observed in **Figure 6-a** is favorable for chemiresistive gas sensing because it provides a comparatively large amount of exposed oxide surface while simultaneously generating numerous particle–particle and crystallite–crystallite contacts within the electrically active network. The open spaces between overlapping crystallites can facilitate access of the surrounding gas atmosphere to internal portions of the sensing layer, while the large number of junctions provides multiple locations at which adsorption-induced changes in surface charge and local resistance may influence the overall conductance. Complementary EDS analysis, not included shows signals attributable to Mg, Mo, and O, confirming the presence of the constituent elements expected for magnesium molybdate. The strong features in the approximately 2–2.5 keV region contain contributions from both the Mo L lines and Au-related emission, while additional Au peaks are evident at higher energies. The Au signal originates from the conductive Au coating applied during SEM specimen preparation and is therefore extrinsic to the $MgMoO_4$ composition. Importantly, no other intense elemental signals are apparent in the measured spectrum.

Previous investigations of hydrothermally synthesized $MgMoO_4 \cdot H_2O$ established its triclinic crystal structure and thermal dehydration behavior, providing a structural basis for distinguishing the hydrated precursor from the thermally processed magnesium molybdate phase [74]. For **$MgMoO_4$**, the experimental X-ray diffraction pattern shown in **Figure 6-b** exhibits a series of well-defined reflections over the investigated 20-70° $2\theta$ range. The principal reflections occur at approximately 22.93°, 23.32°, 24.24°, 26.85°, 28.19°, 31.88°, and 32.53°, together with numerous lower-intensity reflections at higher diffraction angles. Comparison with the supplied reference pattern, PDF 01-084-1686, also presented in **Figure 6-b**, shows close correspondence between both the positions and relative distribution of the principal diffraction features. In particular, the intense reflections near 22.9°, 26.9°, and the closely spaced group around 31.9-32.5° reproduce the characteristic reference pattern of $MgMoO_4$. Small systematic differences in peak position, generally on the order of approximately 0.1-0.2° $2\theta$ for the strongest low-angle reflections, are minor relative to the overall agreement and may reflect instrumental zero-offset or specimen-displacement effects. No intense additional diffraction features are apparent that would require assignment to a major secondary crystalline phase. The diffraction data therefore support formation of crystalline $MgMoO_4$.

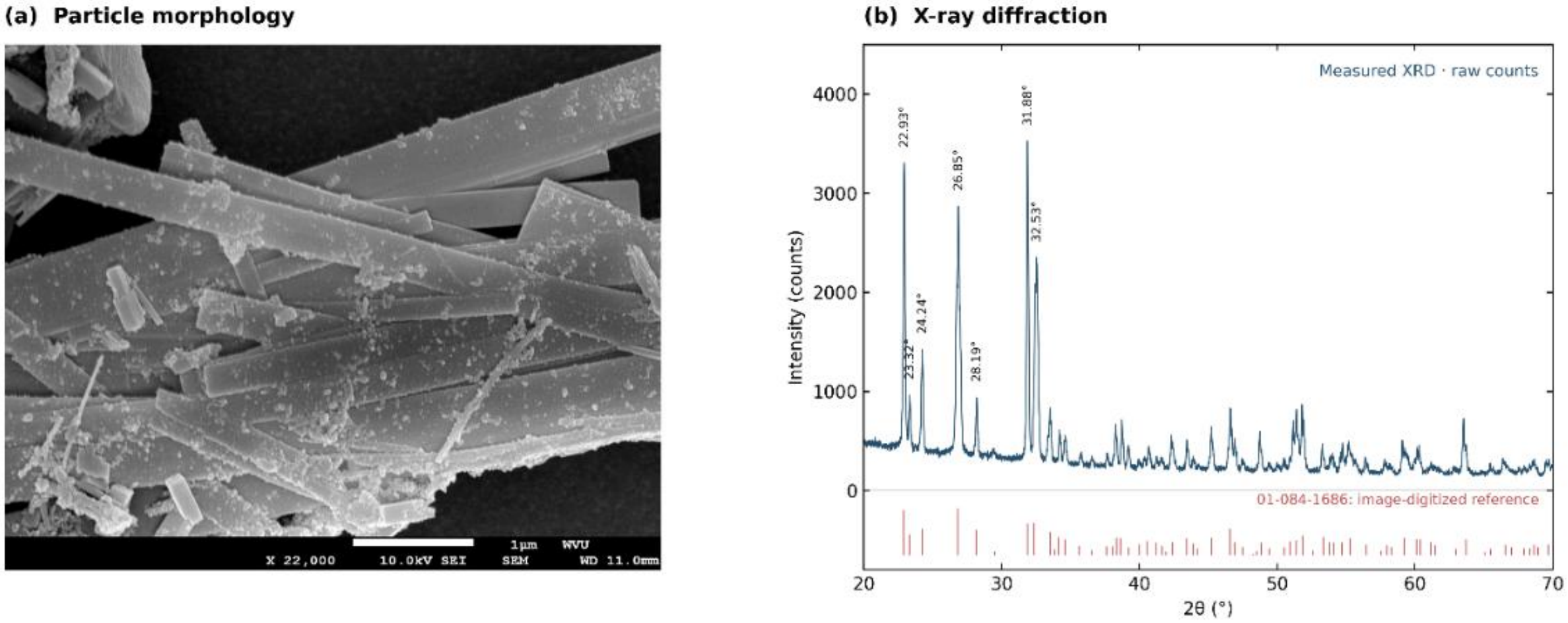

**Figure 6:** Structural and morphological characterization of $MgMoO_4$. **(a)** SEM micrograph showing the strongly anisotropic microstructure composed of elongated plate-/blade-like crystallites assembled into loosely packed, overlapping bundles and decorated by finer particulates. The bundled architecture generates numerous intercrystallite junctions and open spaces that provide a surface-accessible morphology favorable for gas-solid interaction during chemiresistive sensing. **(b)** Experimental X-ray diffraction pattern of thermally processed $MgMoO_4$ together with the reference diffraction positions from PDF 01-084-1686. The principal reflections show close agreement with the reference pattern, supporting formation of crystalline $MgMoO_4$.

### 3.2.2 $NiWO_4$

The morphology and crystal structure of the $NiWO_4$ powder are presented in **Figure 7**. The SEM micrograph in **Figure 7-a** shows a heterogeneous particulate morphology composed predominantly of rounded to near-spherical submicrometre- to micrometre-sized particles. Many particles exhibit smooth, curved surfaces, while some display weak faceting or polygonal outlines. Smaller particles decorate the surfaces of larger grains and occupy the interparticle regions, and localized agglomeration is evident throughout the powder. Open spaces remain visible between adjacent particles and agglomerates. This morphology provides a substantial amount of exposed oxide surface together with numerous grain-grain contacts and gas-accessible pathways, features that can be advantageous for chemiresistive sensing. The XRD pattern in **Figure 7-b** exhibits sharp and well-defined reflections, confirming the crystalline nature of the $NiWO_4$ powder. The indexed reflections include (010), (100), (011), (110), (111), (020), (002), (200), (102), (202), (113), (311), and (302)**,** with the strongest peak corresponding to the (111) plane near $31°$ $2\theta$**.** Additional prominent reflections occur at higher diffraction angles, including the strong (202) reflection and the higher-angle (113), (311), and (302) reflections, consistent with the expected diffraction behavior of crystalline $NiWO_4$.

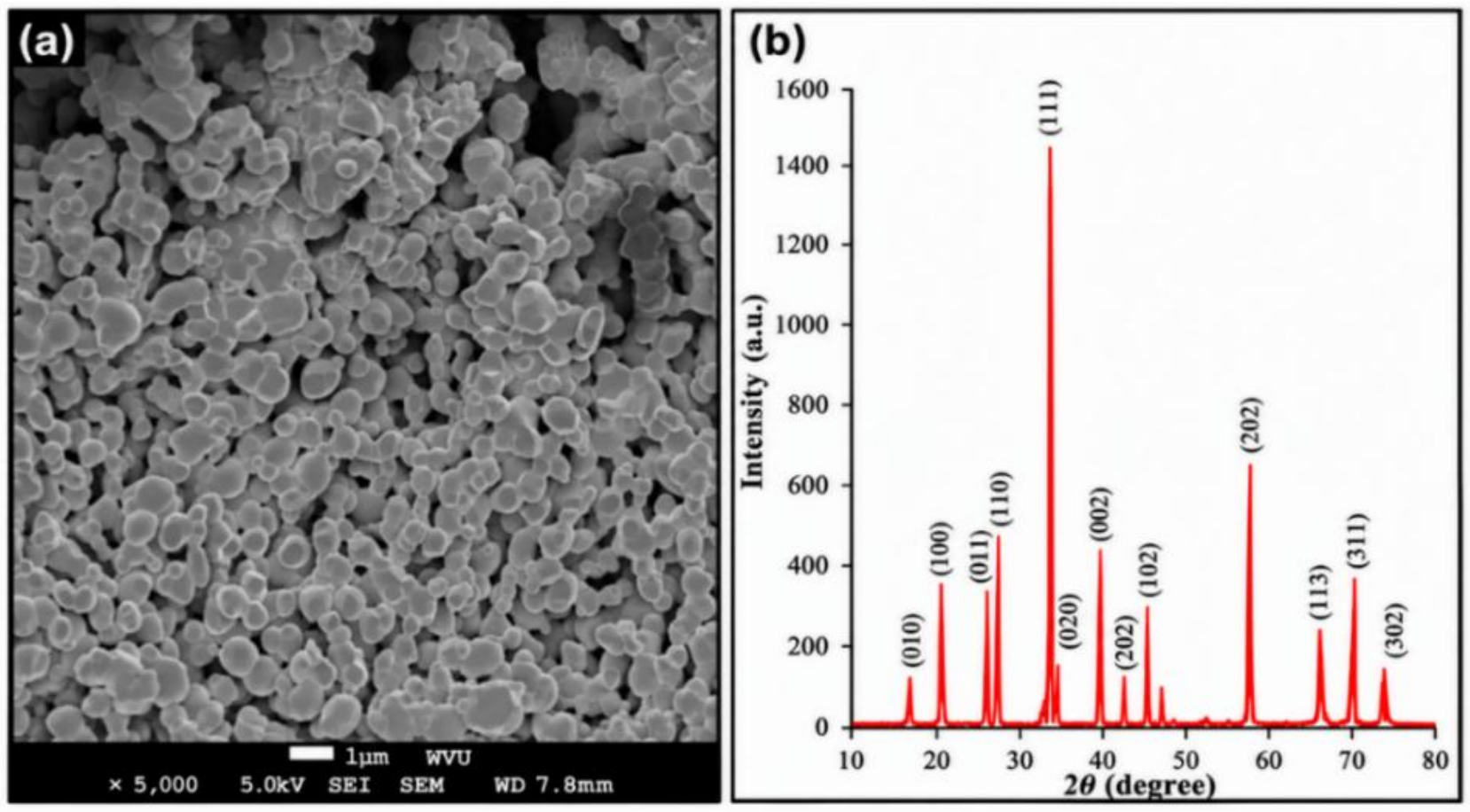

**Figure 7:** Morphological and structural characterization of $NiWO_4$. **(a)** SEM micrograph of the $NiWO_4$ powder showing a heterogeneous, agglomerated particulate morphology composed of regularly shaped and partially faceted submicrometre- to micrometre-sized particles, with numerous particle–particle contacts and open interparticle spaces. **(b)** XRD pattern shows the principal indexed reflections associated with the crystalline nickel tungstate phase, including the (010), (100), (011), (110), (111), (020), (002), (202), (102), (113), (311), and (302) planes. The dominant (111) reflection and the sharp, well-resolved diffraction peaks indicate good crystallinity of the $NiWO_4$ powder.

## 3.3. $SO_2$ sensing performance at 600 °C, Surface chemistry, Structure-property relationships and sensing interpretation

Following the description of the sensor architecture and measurement platform in **Section 3.1**, and the structural, morphological, and compositional characterization of $MgMoO_4$ and $NiWO_4$ in **Section 3.2**, the chemiresistive responses of the sensing compositions toward $SO_2$ were evaluated at 600 °C under a controlled $O_2/N_2$ background. The materials exhibited distinct resistance changes upon $SO_2$ exposure, reflecting differences not only in response magnitude but also in response characteristic, concentration dependence, and recovery behavior. The sensing results are therefore interpreted in the context of both the micro-device configuration established in **Section 3.1** and the material-specific crystallographic, morphological, and, where available, surface-chemical characteristics established in **Section 3.2**, with the aim of identifying relationships among oxide composition, surface reactivity, charge transport, and high-temperature $SO_2$ response.

The sensing protocol comprised $SO_2$ concentrations of 500, 1000, and 2000 ppm applied in sequential increasing and decreasing concentration steps, together with repeated exposures of different duration. In addition to the maximum resistance change, the comparison considers response and recovery behavior, concentration dependence, reversibility, repeatability, and stability of the local pre-exposure baseline. This approach provides a more complete assessment of sensing performance than response magnitude alone and enables the electrical response to be interpreted in relation to both device configuration and material structure. The discussion begins with $MgMoO_4$ and then leads $NiWO_4$ for both the dynamic resistance response, concentration dependence, reversibility, exposure-time dependence, and baseline evolution are examined first.

### 3.3.1 $MgMoO_4$: $SO_2$ response and proposed oxygen-exchange/defect mechanism at 600 °C

The dynamic $SO_2$ response of the $MgMoO_4$ microsensor at 600 °C is presented in **Figure 8-a**, while **Figure 8-b** illustrates a representative 2000 ppm exposure and the subsequent recovery. $SO_2$ exposure produces a decrease in resistance, corresponding to an n-type response. During the principal concentration sequence, the response magnitude increases as the $SO_2$ concentration rises from 500 to 1000 and 2000 ppm and decreases during the descending concentration steps. Restoration of the 1% $O_2/N_2$ reference atmosphere produces recovery toward the pre-exposure resistance. These observations demonstrate concentration-dependent conductance modulation and substantial electrical reversibility over the investigated measurement interval. The response also depends strongly on exposure duration. At corresponding concentrations, the 20 min exposures produce larger resistance changes than the 5 min exposures, while the 2000 ppm pulses of 30, 15, and 7.5 s generate progressively smaller signals. The longer exposures exhibit a relatively rapid initial resistance decrease followed by a slower evolution toward an apparent limiting response.

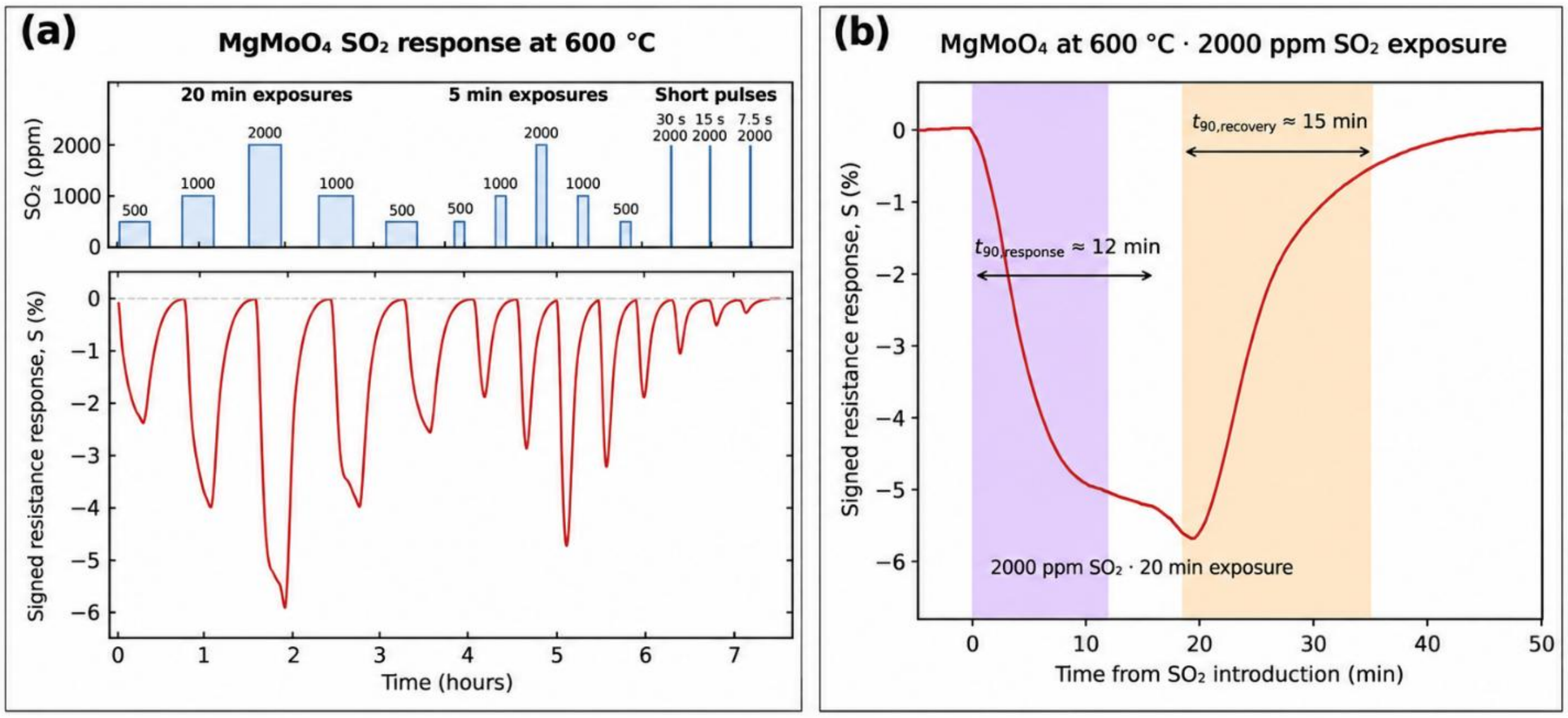

**Figure 8:** $SO_2$ sensing characteristics of the $MgMoO_4$ microsensor at 600 °C. **(a)** Dynamic resistance response during sequential exposures to 500, 1000, and 2000 ppm $SO_2$ for 20 and 5 min, followed by short pulses of 2000 ppm $SO_2$ lasting 30, 15, and 7.5 s. **(b)** Representative response to 2000 ppm $SO_2$ during a 20 min exposure and subsequent recovery, illustrating approximate response and recovery times ($t_{90}$) of 12 and 15 min, respectively, determined at 90% of the end-of-exposure resistance change and its reversal. All measurements were performed in 1 vol% $O_2$ balanced with $N_2$ at a total flow rate of 50 sccm. The resistance response is defined as $S = 100(R_{SO_2} - R_0)/R_0$, where $R_{SO_2}$ is the instantaneous resistance during $SO_2$ exposure and $R_0$ is the resistance immediately before exposure. Negative response values indicate a decrease in resistance upon $SO_2$ introduction

For the representative 2000 ppm $SO_2$ cycle (**Figure 8b**), response and recovery times are approximately 12 and 15 min, respectively. These relatively slow kinetics reflect coupled gas-surface reactions, oxygen exchange, and charge redistribution across interconnected $MgMoO_4$ grains. The initially anisotropic, loosely packed crystallite bundles **(Section 3.2)** provide interparticle openings and electrically active contacts. To investigate the underlying surface chemistry, post-test XPS focused on Mo oxidation states, as Mg remains predominantly $Mg^{2+}$. The Mo 3d spectrum (**Figure 10**) reveals $Mo^{6+}$ (67.5%) and a $Mo^{5+}$ contribution (32.5%). Within the proposed sensing mechanism below, reduced Mo centers will participate in oxygen activation, while $SO_2$–surface oxygen reactions and subsequent oxygen replenishment will contribute to resistance modulation and recovery, as discussed below.

At 600 °C, the $SO_2$ sensing response can be interpreted within a dynamic oxygen-exchange framework involving oxygen adsorption, dissociation, lattice incorporation, and redistribution. Temperature-dependent investigations of defective $MoO_{3-x}$ and $WO_{3-x}$ have demonstrated changes in the relative populations of chemisorbed and lattice-associated oxygen and reversible oxygen incorporation into the near-surface lattice. These findings support the coexistence of dynamically exchanging oxygen populations at elevated temperatures. During sensing, $SO_2$ was introduced while maintaining a continuous supply of 1 vol% $O_2$ at a total flow rate of 50 sccm. The overall surface-mediated oxidation of $SO_2$ through interaction with reactive oxygen species is represented by Equation 1:

$$\mathrm{SO_2(g)} + \frac{1}{2}\mathrm{O_2(g)} \rightarrow \mathrm{SO_3(g)} \qquad \text{Eq. 1}$$

A $MgMoO_4$-specific defect model can be formulated using Kröger–Vink notation. Here, $\mathbf{O_O^{\times}}$ denotes oxygen occupying a regular oxygen site, $\mathbf{V_O^{\bullet\bullet}}$ a doubly positively charged oxygen vacancy, and $\boldsymbol{e'}$ an electron. The symbols $\mathbf{Mo_{Mo}^{\times}}$ and $\mathbf{Mo_{Mo}}'$ denote $Mo^{6+}$ and reduced $Mo^{5+}$, respectively, on regular Mo sites. These effective charges are defined relative to the nominal $Mg^{2+}$–$Mo^{6+}$–$O^{2-}$ lattice. The relationship between lattice oxygen removal, oxygen-vacancy formation, and the generation of excess electronic charge is described by Equation 2. The excess electrons generated through oxygen-vacancy formation may localize on neighboring $Mo^{6+}$ centers, resulting in their formal reduction to $Mo^{5+}$, as expressed in Equation 3.

$$\mathrm{O_O^{\times}} \rightleftharpoons \mathrm{V_O^{\bullet\bullet}} + \frac{1}{2}\mathrm{O_2(g)} + 2\mathrm{e}' \qquad \text{Eq. 2}$$

$$\mathrm{Mo_{Mo}^{\times}} + \mathrm{e}' \rightleftharpoons \mathrm{Mo_{Mo}'} \qquad \text{Eq. 3}$$

Combining Equation 2 with two instances of Equation 3 establishes the direct defect-chemical relationship between oxygen-vacancy formation and $Mo^{6+}/Mo^{5+}$ redox conversion, as represented by Equation 4:

$$\mathrm{O_O^{\times}} + 2\mathrm{Mo_{Mo}^{\times}} \rightleftharpoons \mathrm{V_O^{\bullet\bullet}} + \frac{1}{2}\mathrm{O_2(g)} + 2\mathrm{Mo_{Mo}'} \qquad \text{Eq. 4}$$

Equation 4 represents oxygen-vacancy formation compensated by formal reduction of two $Mo^{6+}$ centers to $Mo^{5+}$. It provides a basis for describing an oxygen-deficient surface or near-surface region schematically as $MgMoO_{4-x}$. Equation 4 provides the defect-chemical foundation for the formation of reduced $Mo^{5+}$ environments, which are proposed to participate in subsequent dissociative oxygen chemisorption, dynamic lattice oxygen replenishment, and $SO_2$ oxidation.

Oxygen deficiency were compensated exclusively by $Mo^{6+}/Mo^{5+}$ reduction, the corresponding idealized composition would be expressed by Equation (5):

$$\mathrm{Mg^{2+}(Mo^{6+}_{1-2x}Mo^{5+}_{2x})O^{2-}_{4-x}} \qquad \text{Eq. 5}$$

Equation 5 represents an idealized charge-compensation model linking oxygen nonstoichiometry to $Mo^{6+}/Mo^{5+}$ populations. Distinguishing oxygen-vacancy formation from electron localization is important because the excess electrons do not necessarily become mobile conduction-band carriers. Instead, they may occupy localized Mo-centered electronic states and contribute to electrical transport through thermally activated electron hopping between neighboring $Mo^{5+}$ and $Mo^{6+}$ sites. Related first-principles calculations on oxygen-deficient $NiMoO_4$ demonstrate that oxygen vacancies modify the electronic states near the Fermi level and enhance the calculated conductivity [75]. These findings support the role of oxygen-vacancy-associated electronic structure and Mo-centered charge redistribution in the electrical response of molybdate-based sensing materials. Within the proposed dynamic oxygen-exchange mechanism, the transfer of reactive lattice oxygen to $SO_2$, accompanied by oxygen-vacancy formation and electron release, is represented by Equation 6.

$$\mathrm{SO_2(g) + O_O^{\times} \rightarrow SO_3(g) + V_O^{\bullet\bullet} + 2e'} \qquad \text{Eq. 6}$$

If the released electrons localize on neighboring Mo centers, the equivalent net reaction becomes

$$\mathrm{SO_2(g) + O_O^{\times} + 2Mo_{Mo}^{\times} \rightarrow SO_3(g) + V_O^{\bullet\bullet} + 2Mo_{Mo}{}'} \qquad \text{Eq. 7}$$

Equations 6 and 7 represent alternative electronic descriptions of the same oxygen-transfer event, coupling $SO_2$ oxidation with oxygen-vacancy formation and Mo-centered charge redistribution within $MgMoO_4$. A complementary, potentially faster reaction pathway involves the direct consumption of reactive chemisorbed oxygen before its incorporation into the lattice. Within this pathway, reduced $Mo^{5+}$ surface centers are proposed to facilitate dissociative $O_2$ chemisorption, generating reactive oxygen species that participate directly in $SO_2$ oxidation. Using * to denote an available surface adsorption site, the corresponding reactions can be expressed as follows in Equations 8.

$$\mathrm{SO_2(g) + O_{ads}^{-} \rightarrow SO_3(g) + e' + *} \qquad \text{Eq. 8}$$

Consumption of electron-trapping surface oxygen can return charge to the oxide. At 600 °C, this pathway may coexist with lattice-associated oxygen exchange rather than require a persistent, uniform layer of one chemisorbed species. The importance of oxygen supplied from surface, lattice, and interstitial environments was previously demonstrated for high-temperature $SrMoO_4$ sensors. Oxygen-deficiency in $MgMoO_{4-x}$ influence $SO_2$ adsorption and activation through undercoordinated cations and altered local electronic states. Rodriguez *et al.* showed that oxygen vacancies enabled $SO_2$ decomposition on MgO(100) [76]. This provides an analogy for defect-assisted sulfur interaction in $MgMoO_{4-x}$. Oxygen redistribution can support continued reaction after the initially accessible oxygen population has been perturbed. Vacancy-mediated oxygen migration between neighboring oxygen sites $a$ and $b$ can be represented by Equation 9.

$$\mathrm{O}_{\mathrm{O,a}}^{\times} + \mathrm{V}_{\mathrm{O,b}}^{\bullet\bullet} \rightleftharpoons \mathrm{V}_{\mathrm{O,a}}^{\bullet\bullet} + \mathrm{O}_{\mathrm{O,b}}^{\times} \qquad \text{Eq. 9}$$

This exchange transfers an oxygen ion while moving the vacancy in the opposite direction. It does not itself create electrons, but it can redistribute oxygen availability and thereby couple subsurface defects to surface reactions. Mixed ionic-electronic transport has been reported for $MgMoO_4$ in pressure-dependent impedance experiments [77], supporting consideration of both transport contributions. The continuously supplied oxygen can replenish oxygen vacancies through the incorporation reaction represented by Equation 10:

$$1/2\,\mathrm{O}_2(\mathrm{g}) + \mathrm{V}_{\mathrm{O}}^{\bullet\bullet} + 2\mathrm{e}' \rightarrow \mathrm{O}_{\mathrm{O}}^{\times} \qquad \text{Eq. 10}$$

Alternatively, when charge compensation is expressed through Mo-centered electronic states, oxygen incorporation accompanied by $Mo^{5+}$ oxidation to $Mo^{6+}$ can be represented by Equation 11:

$$1/2\,O_2(g) + V_O^{\bullet\bullet} + 2\mathrm{Mo}_{\mathrm{Mo}}{}' \rightarrow O_O^{\times} + 2\mathrm{Mo}_{\mathrm{Mo}}^{\times} \qquad \text{Eq. 11}$$

Oxygen replenishment can occur during $SO_2$ exposure as well as during recovery. During exposure, oxygen consumption and replenishment compete, generating a time-dependent defect and charge distribution. After $SO_2$ removal, the consumption pathway diminishes while oxygen incorporation continues, favoring restoration of the reference state and recovery of the resistance. This competition provides a mechanistic explanation for the smaller responses observed during shorter $SO_2$ exposures. A longer exposure allows more time for surface reaction, oxygen redistribution, and adjustment of the conducting network. A 5 min exposure interrupts these processes earlier, while pulses lasting only seconds probe their earliest stages.

## Post-Test Microstructure and Mo 3d Surface Chemistry of $MgMoO_4$

The post-test morphology of $MgMoO_4$ is presented in **Figure 9**. Compared with the initially elongated plate-/blade-like crystallites described in **Section 3.2** and illustrated in **Figure 6-a**, the tested material exhibits substantial microstructural transformation into a coarsened particulate structure comprising irregularly shaped and partially faceted submicrometre- to micrometre-scale grains. The lower-magnification SEM image (**Figure 9-a**) reveals heterogeneous grain aggregates, localized particle agglomeration, and extensive open interparticle regions. At higher magnification (**Figure 9-b**), pronounced grain growth, localized neck formation, and partially coalesced interfaces become more evident, with smaller crystallites remaining attached to larger grains. Grayscale image segmentation indicates an apparent two-dimensional interparticle void-area fraction of approximately 27%, demonstrating that substantial open regions remain as a result of coarsening. Similar evolution toward faceted micrometric $MgMoO_4$ agglomerates following high-temperature treatment has been reported alongside XPS evidence of oxygen-related defect states [78]. The observed morphological transformation is consistent with thermally activated grain growth during high-temperature processing and operation, accompanied by partial loss of the original fine-scale features. Notably, the initially highly anisotropic and loosely interwoven bundles of elongated crystallites may have contributed to the retention of an open, highly porous architecture by limiting dense particle packing during subsequent thermal coarsening. The remaining interparticle spaces provide potential pathways for $SO_2$ diffusion toward accessible reactive surfaces, while grain necks and interconnected crystallites support electrical charge transport through the sensing layer. This combination of gas-accessible porosity and interparticle electrical connectivity is favorable for chemiresistive $SO_2$ detection and is consistent with the observed concentration-dependent resistance changes and electrical recovery at 600 °C.

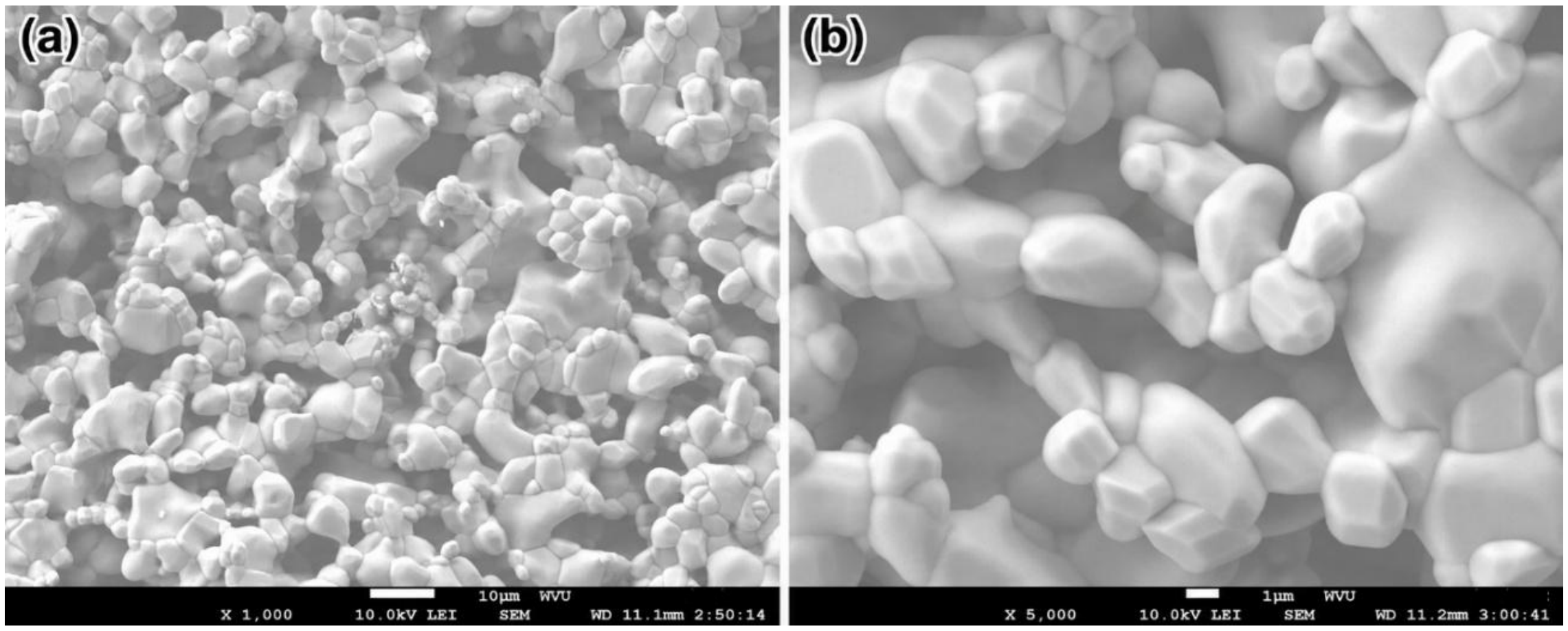

**Figure 9:** Post-test scanning electron microscopy (SEM) characterization of the $MgMoO_4$ sensing material following high-temperature $SO_2$ exposure. **(a)** Lower-magnification SEM micrograph showing a coarsened particulate microstructure comprising irregularly shaped and partially faceted grains, interconnected aggregates, and substantial open interparticle regions. **(b)** Higher-magnification SEM image revealing pronounced grain growth, localized neck formation, and partial particle coalescence. Despite thermally induced microstructural coarsening, the sensing layer retains an open, interconnected porous architecture, providing gas-accessible pathways and grain–grain electrical contacts favorable for high-temperature chemiresistive sensing.

The corresponding post-test Mo 3d XPS spectrum is shown in **Figure 10.** The spectrum is dominated by the Mo 3d spin-orbit doublet. A two-doublet model was therefore used, employing pseudo-Voigt profiles, a fixed 3.13 eV spin-orbit separation, a 3:2 Mo $3d_{5/2}$ $3d_{3/2}$ area ratio, and a common fitted width of approximately 1.42 eV. These values are consistent with established fitting procedures for Mo oxide spectra [79]. Following C 1s referencing, the dominant doublet occurs at 233.25 eV for Mo $3d_{5/2}$ and 236.38 eV for Mo $3d_{3/2}$, contributing approximately 67.5% of the fitted envelope and being assigned predominantly to $Mo^{6+}$. The second doublet is centered at 232.06 and 235.19 eV, contributes approximately 32.5%, and is tentatively assigned to a $Mo^{5+}$-like reduced-Mo contribution. The fitted positions are consistent with literature values for oxidized and partially reduced Mo. Direct $MgMoO_4$ measurements have reported $Mo^{6+}$ $3d_{5/2}$ near 232.3 eV [78], while $MoO_x$ studies place $Mo^{6+}$ broadly near 232-233 eV and lower-valence Mo contributions at lower binding energy [79,81]. Greiner *et al.* reported $Mo^{6+}$ near approximately 232.5 eV and $Mo^{5+}$ near 231.0 eV, while emphasizing that oxidized-Mo binding energies may vary by approximately ±0.5 eV with Fermi-level position, defects, and chemical environment [81]. Dürr *et al.* reported $Mo^{6+}$ components in a molybdate framework at approximately 232.9/236.0 eV and a lower-binding-energy $Mo^{5+}$ doublet near 231.4/234.4 eV in nickel molybdate hydrate [80].

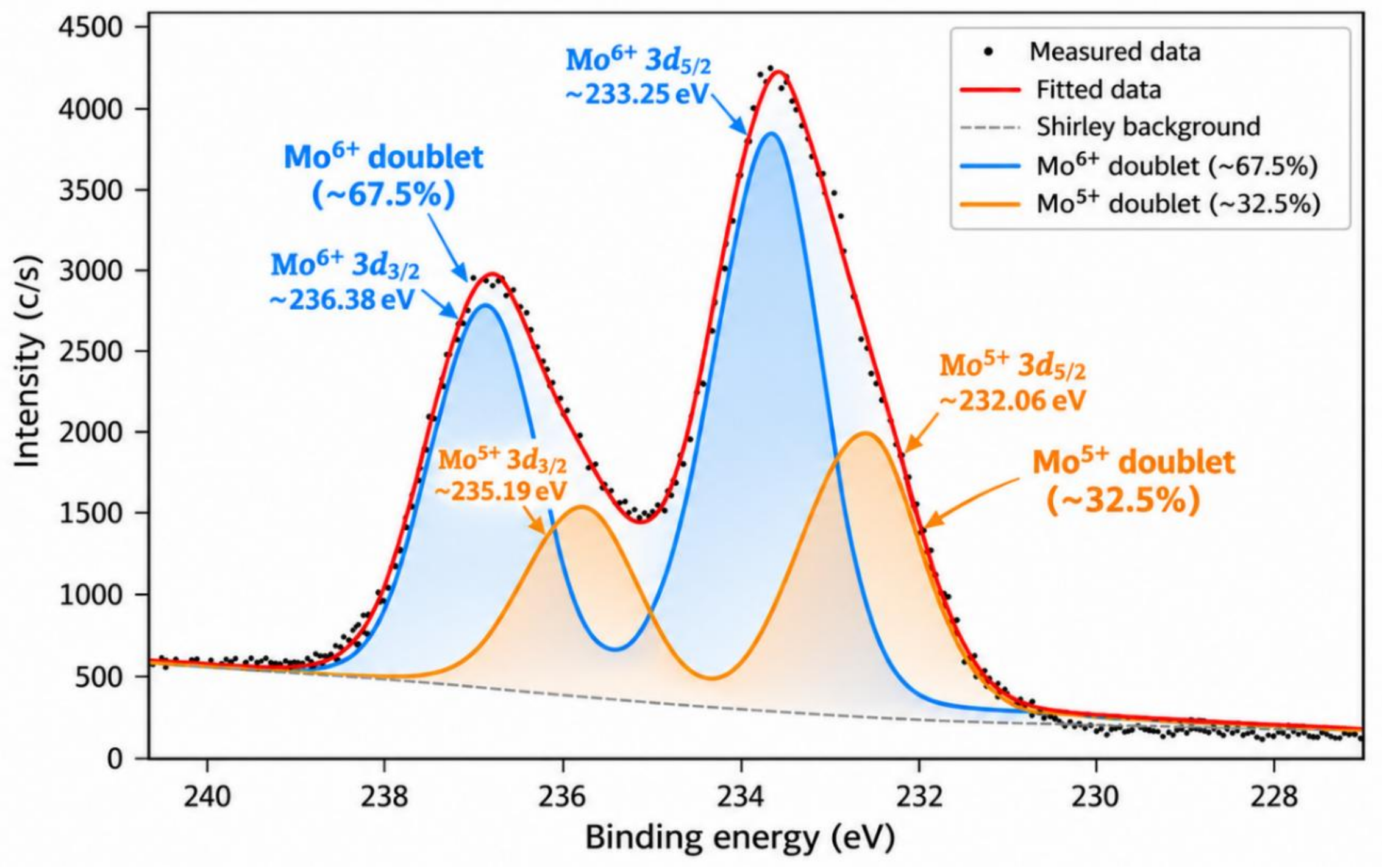

**Figure 10:** Post-test Mo 3d XPS spectrum of $MgMoO_4$ fitted using two spin-orbit doublets. The dominant $Mo^{6+}$ contribution is centered at approximately 233.25 and 236.38 eV and accounts for 67.5% of the fitted envelope, whereas the lower-binding-energy $Mo^{5+}$-candidate contribution occurs at approximately 232.06 and 235.19 eV and accounts for 32.5%. The fit employed a 3.13 eV spin-orbit separation, a 3:2 Mo $3d_{5/2}$ $3d_{3/2}$ area ratio, pseudo-Voigt line shapes, and a shared width of approximately 1.42 eV.

The two-doublet fit gives 67.5% $Mo^{6+}$ and 32.5% $Mo^{5+}$ using a Shirley-background. The fitted binding energies, spin-orbit separation, relative areas, and corresponding chemical-state assignments are summarized in **Table 1.**

**Table 1.** Two-doublet fit of the post-test $MgMoO_4$ Mo 3d spectrum.

| **Chemical-state assignment** | **Mo $3d_{5/2}$ (eV)** | **Mo $3d_{3/2}$ (eV)** | **ΔSO (eV)** | **Relative Percentage (%)** |
| --- | --- | --- | --- | --- |
| **$Mo^{6+}$** | **233.25** | **236.38** | **3.13** | **67.5** |
| **$Mo^{5+}$** | **232.06** | **235.19** | **3.13** | **32.5** |

## Integrated Interpretation of $SO_2$ Response and Recovery for $MgMoO_4$

The lower-binding-energy contribution in the post-test Mo 3d spectrum is directly relevant to the oxygen-vacancy-mediated $SO_2$ sensing mechanism. Oxygen-vacancy formation generates excess electronic charge that can localize on neighboring Mo centers, promoting $Mo^{6+} \rightarrow Mo^{5+}$ reduction. First-principles calculations on oxygen-deficient $CoMoO_4$ indicate that oxygen vacancies introduce electronic states near the Fermi level, enhance Mo 3d-associated electron localization, and increase calculated conductivity [82]. Although $CoMoO_4$ differs electronically from $MgMoO_4$, these findings provide a relevant molybdate precedent linking oxygen deficiency, Mo-centered electronic states, and electrical conductivity.

At 600 °C under continuous 1 vol% $O_2$, $Mo^{5+}$-associated surface centers are proposed to facilitate oxygen chemisorption and dissociation through electron transfer. In Kröger–Vink notation, $Mo_{Mo}^{\prime}$ represents $Mo^{5+}$, $Mo_{Mo}^{\times}$ represents $Mo^{6+}$, $V_{O}^{\bullet\bullet}$ denotes a doubly positively charged oxygen vacancy, $O_{O}^{\times}$ denotes lattice oxygen, $O_{ads}^{-}$ represents negatively charged chemisorbed oxygen, and * denotes an available surface adsorption site. Electron transfer from reduced Mo centers promotes the formation of reactive chemisorbed oxygen, accompanied by the oxidation of $Mo^{5+}$ to $Mo^{6+}$, as represented by Equation 12:

$$\mathrm{O_2(g) + 2* + 2Mo_{Mo}^{\prime} \rightleftharpoons 2O_{ads}^{-} + 2Mo_{Mo}^{\times}} \qquad \text{Eq. 12}$$

Two coupled pathways connect activated oxygen to $SO_2$ oxidation. In Pathway A, $SO_2$ directly consumes chemisorbed oxygen before lattice incorporation, with the accompanying electron transfer regenerating $Mo^{5+}$ centers, as represented by Equation 13:

$$\mathrm{2SO_2(g) + 2O_{ads}^{-} + 2Mo_{Mo}^{\times} \rightarrow 2SO_3(g) + 2* + 2Mo_{Mo}^{\prime}} \qquad \text{Eq. 13}$$

In Pathway B, chemisorbed oxygen incorporates into available oxygen-vacancy sites, replenishing the dynamically exchanging lattice oxygen population, as represented by Equation 14:

$$\mathrm{O_{ads}^{-} + V_{O}^{\cdot\cdot} + e^{\prime} \rightleftharpoons O_{O}^{\times} + *} \qquad \text{Eq. 14}$$

The replenished lattice oxygen can subsequently participate in $SO_2$ oxidation. Equation 7 describes this lattice-associated oxygen-transfer reaction, including oxygen-vacancy formation and the accompanying localization of electronic charge at Mo sites.

These pathways establish a dynamic balance between oxygen consumption by $SO_2$ and continuous replenishment from the 1 vol% $O_2$ atmosphere. Reduced Mo centers participate in oxygen activation, while oxygen vacancies provide lattice-incorporation sites. The resulting $Mo^{6+}/Mo^{5+}$ charge redistribution, together with possible changes in interparticle potential barriers, modulates electrical resistance. The approximately 32.5% $Mo^{5+}$-associated contribution to the fitted post-test Mo 3d spectral area supports the presence of reduced Mo environments and is consistent with this oxygen-vacancy-coupled redox mechanism. The relatively slow redistribution of chemisorbed and lattice-associated oxygen, oxygen vacancies, and Mo-centered electronic charge provides a mechanistic framework for the progressive resistance decrease and exposure-duration-dependent sensing characteristics observed in **Figure 8**. Following $SO_2$ removal, continued oxygen adsorption and lattice replenishment favor Mo reoxidation and electrical recovery.

### 3.3.2 $NiWO_4$: $SO_2$ response, surface restructuring, and proposed defect mechanism at 600 °C

The dynamic $SO_2$ sensing characteristics of the $NiWO_4$ microsensor at 600 °C are presented in **Figure 11**, including the complete concentration- and exposure-duration-dependent response (**Figure 11-a**), a representative 2000 ppm $SO_2$ exposure and recovery cycle (**Figure 11-b**), and a direct comparison of 5 and 20 min exposures at 2000 ppm $SO_2$ (**Figure 11-c**). As shown in **Figure 11-a**, the $NiWO_4$ microsensor exhibits an n-type-like response characterized by a decrease in resistance upon $SO_2$ exposure, followed by recovery toward the reference resistance after restoration of the 1 vol% $O_2/N_2$ atmosphere. The response magnitude increases with $SO_2$ concentration. Several exposures exhibit a sharp initial resistance decrease followed by partial relaxation while $SO_2$ remains present. The representative 2000 ppm $SO_2$ transient in **Figure 11-b** illustrates this behavior in greater detail. The resistance initially decreases by approximately 8%, followed by partial relaxation toward an approximately 6% resistance decrease by the end of the 20 min exposure. Using the end-of-exposure resistance change as the reference amplitude, the first crossing of the 90% response level occurs after approximately 1 min, whereas recovery of 90% of that change requires approximately 12 min. These values demonstrate strongly asymmetric response and recovery kinetics, with the initial resistance decrease developing considerably faster than restoration of the reference state.

The direct comparison in **Figure 11-c** further demonstrates that the 5 and 20 min exposures produce similarly rapid initial resistance decreases, with both reaching transient response magnitudes approaching 8%. However, their subsequent evolution differs substantially. Following the 5 min exposure, restoration of the reference atmosphere produces progressive electrical recovery, whereas the 20 min exposure reveals continued partial relaxation while $SO_2$ remains present. This distinction indicates that much of the initial resistance modulation develops during the earliest stage of exposure, while longer exposure primarily reveals slower adjustments within the sensing layer rather than a larger maximum response. Unlike $MgMoO_4$, which exhibits more progressive resistance changes during prolonged $SO_2$ exposure, the $NiWO_4$ response is characterized by rapid initial modulation and subsequent relaxation. This behavior is consistent with competing gas–surface reactions, oxygen replenishment, and interfacial charge redistribution, potentially influenced by the distinct Ni- and W-centered redox chemistry of the $NiWO_4$.

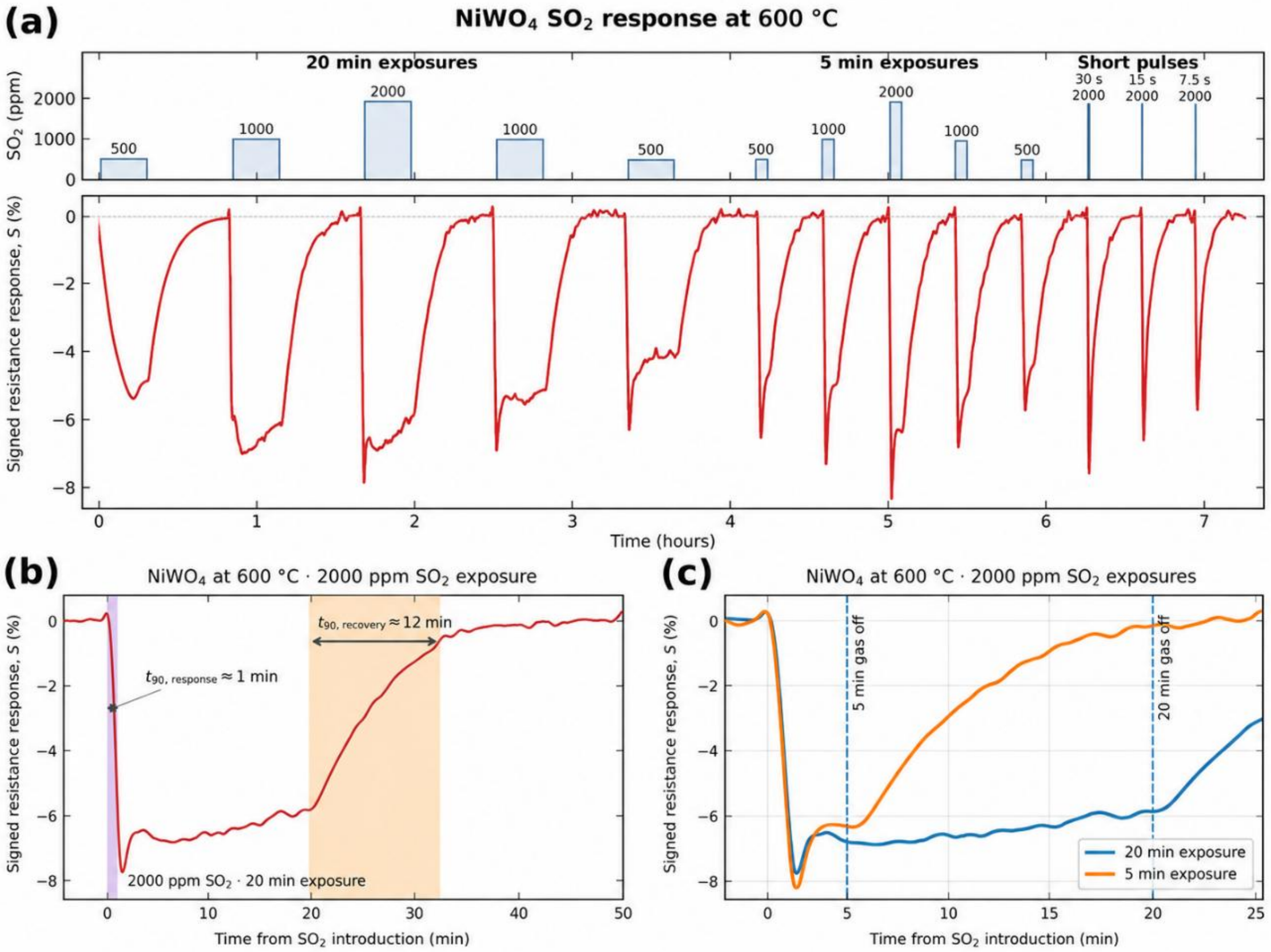

**Figure 11:** $SO_2$ sensing characteristics of the $NiWO_4$ chemiresistive microsensor at 600 °C. **(a)** Dynamic resistance response during sequential exposures to 500, 1000, and 2000 ppm $SO_2$, comprising 20 min and 5 min exposure sequences followed by short 2000 ppm pulses of 30, 15, and 7.5 s. **(b)** Representative 2000 ppm $SO_2$ exposure and subsequent recovery, illustrating a rapid initial resistance decrease of approximately 8%, followed by partial relaxation

toward an approximately 6% resistance decrease during continued exposure. The estimated first-crossing response time and 90% recovery time are approximately 1 and 12 min, respectively, referenced to the end-of-exposure resistance change. **(c)** Comparison of resistance transients during 5 and 20 min exposures to 2000 ppm $SO_2$, highlighting similarly rapid initial responses but distinct subsequent relaxation and recovery behavior. Vertical dashed lines indicate the respective $SO_2$ removal times. The observed resistance decrease is described as an n-type-like chemiresistive response.

## Post-Test Microstructure and Ni and W Surface Chemistry of $NiWO_4$

The post-test SEM image in **Figure 12-a** reveals a heterogeneous microstructure comprising relatively large, smooth-faced grains decorated with smaller, sharply faceted crystallites. The higher-magnification image in **Figure 12-b** resolves angular surface particles and stepped or terraced features on several crystallites. Together with the Ni enrichment identified by complementary EDS measurements (**Figure 15**), this morphology clearly shows the segregation and redistribution of nickel (Ni) ions followed by surface crystal growth. Such restructuring changes the number, geometry, and chemical character of particle contacts and introduces additional interfaces between compositionally distinct regions in the $NiWO_4$. These interfaces can influence both gas-surface reactions and the electrical barriers controlling current through the sensing layer. Sabolsky *et al.* demonstrated that reduction under hydrogen produced Ni particles dispersed over a tungsten-oxide-based support, establishing that the parent tungstate can evolve into a chemically and electrically heterogeneous material [73]. Jacob’s investigation of the Ni-W-O system demonstrated that decreasing oxygen potential changes the stable phase assemblage and can produce Ni together with reduced tungsten oxide [83]. Microscopy studies of nanoparticle exsolution in perovskite oxides by Neagu *et al.* and Wang *et al* in other oxide systems provide complementary mechanistic context, demonstrating that thermally activated cation migration, surface segregation, and particle nucleation can produce metal-rich surface crystallites [84,85].

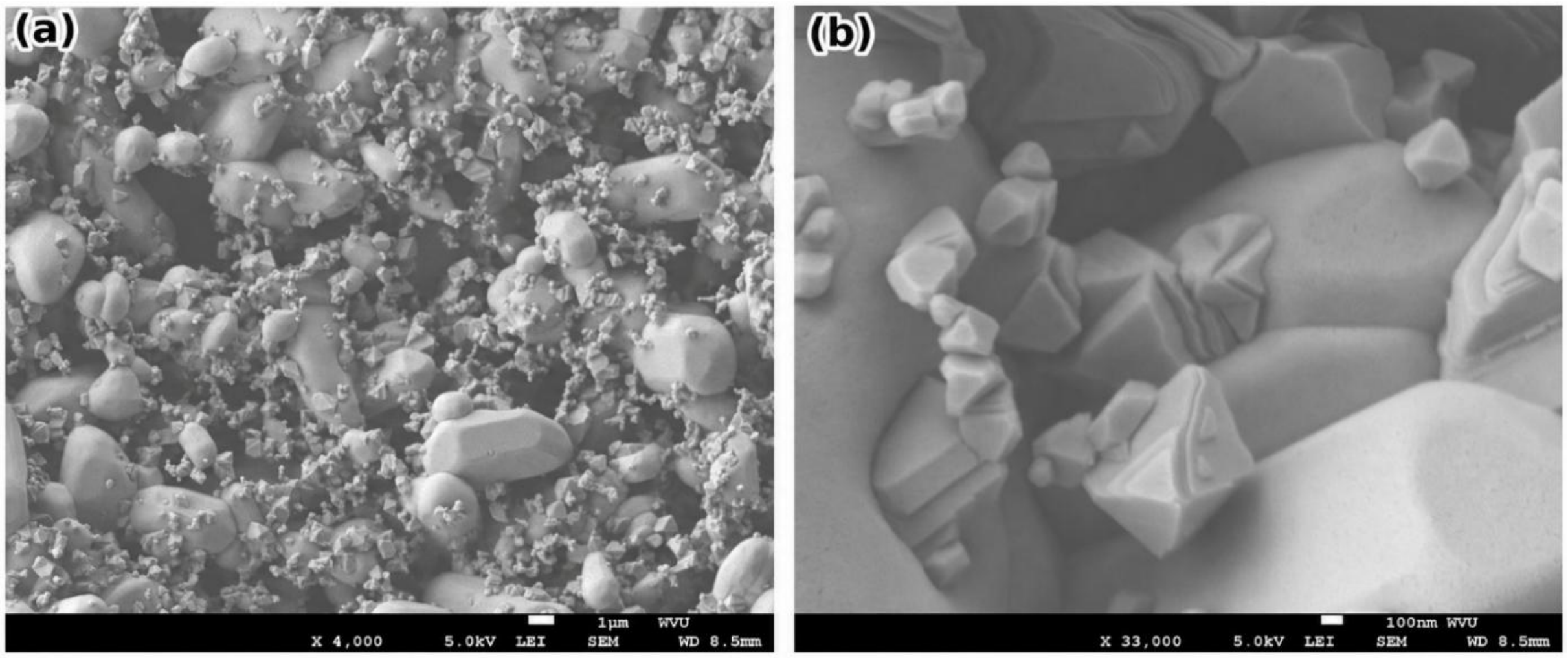

**Figure 12:** Post-test SEM microstructure of the $NiWO_4$-derived sensing material following high-temperature $SO_2$ sensing. **(a)** Overview showing larger, relatively smooth grains decorated with numerous smaller faceted secondary crystallites distributed over grain surfaces, along grain edges, and within intergranular regions. **(b)** Higher-magnification image highlighting the angular particle shapes, well-defined planar faces, pointed vertices, and stepped surface features of the secondary crystallites. Complementary localized EDS analysis identifies Ni enrichment in a sampled secondary-particle region relative to a larger Ni-W-O-containing grain **(Figure 15)**.

The post-test Ni 2p XPS spectrum of $NiWO_4$, presented in **Figure 13**, exhibits a broad and strongly structured envelope spanning the Ni $2p_{3/2}$ and Ni $2p_{1/2}$ regions. The spectrum was therefore fitted over the complete Ni 2p region rather than treating the $2p_{3/2}$ peak independently. Each chemical state was represented by a constrained Ni $2p_{3/2}$-Ni $2p_{1/2}$ doublet, while the broad shake-up features were described separately. This approach is particularly important for Ni because multiplet splitting and satellite intensity strongly influence the apparent peak shape and can otherwise be misinterpreted as additional oxidation states. The spectrum shows contributions from a low-binding-energy $Ni^{0}$/strongly reduced-Ni-like state, a dominant oxidized $Ni^{2+}$ environment, and a higher-binding-energy $Ni^{3+}$contribution, together with separate shake-up satellites. The low-binding-energy component ($Ni^{0}$ metal) is centered at approximately 852.36 eV for Ni $2p_{3/2}$ and 869.46 eV for Ni $2p_{1/2}$. The $Ni^{2+}$ doublet occurs at approximately 853.70 and 871.40 eV, respectively, while the higher-binding-energy candidate $Ni^{3+}$ contribution is centered at approximately 856.17 and 873.96 eV. Broad shake-up features are located near 860.80 eV in the $2p_{3/2}$ region and 878.86 eV in the $2p_{1/2}$ region. The post-test XPS interpretation of metal-like and oxidized Ni contributions complements the microstructural picture. Kwok et al. [86] observed NiO hillocks on passivated, truncated-octahedral Ni particles, while Feygenson et al. [87] demonstrated crystalline Ni/NiO transformations during high-temperature reduction and oxidation. These findings establish a basis for considering reduction-oxidaition alongside segregation and faceted growth when relating particle morphology to the measured Ni chemical states.

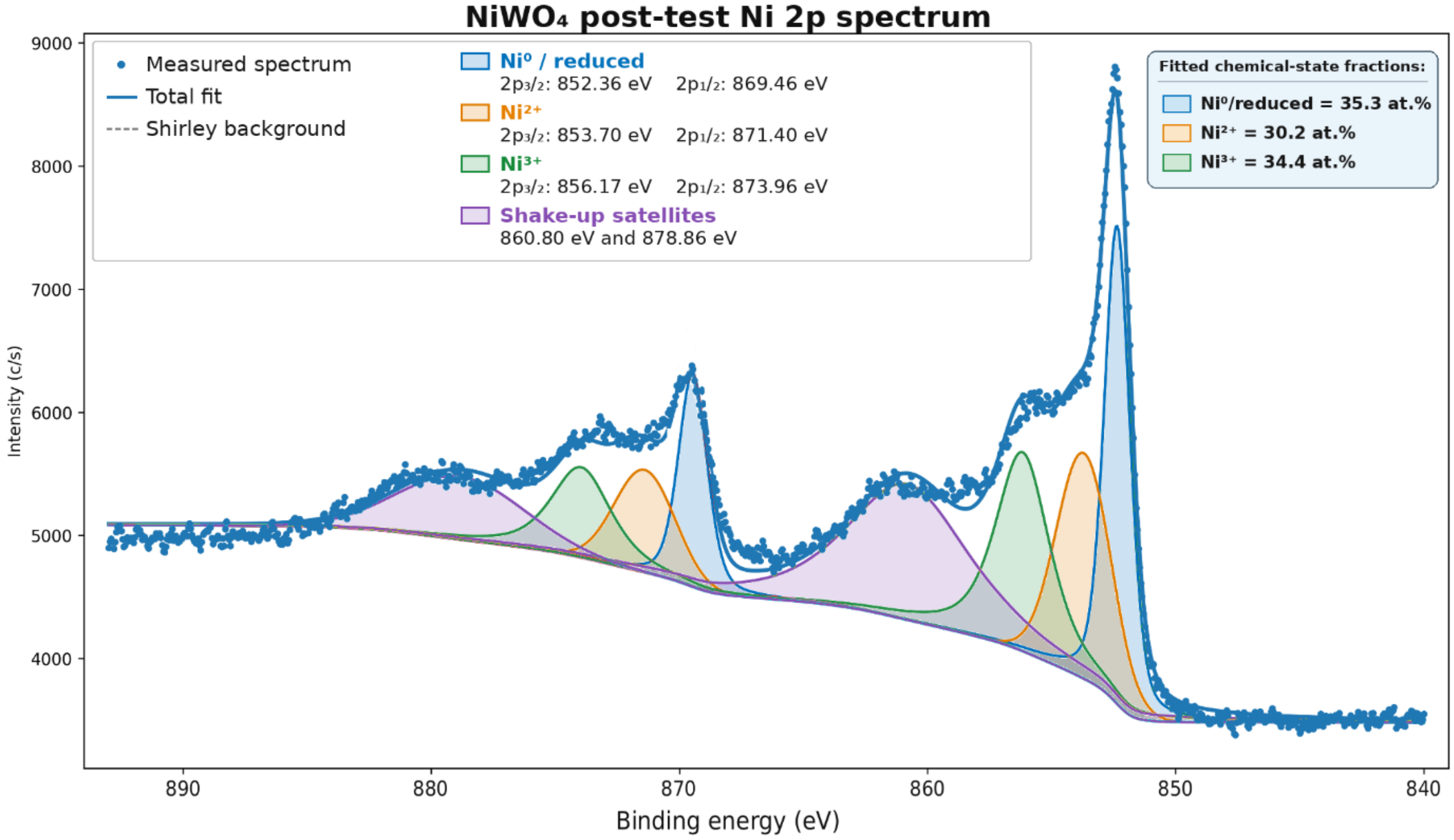

**Figure 13:** Post-test Ni 2p XPS spectrum of $NiWO_4$ following $SO_2$ sensing at 600 °C. The sensor was cooled under an $N_2$ atmosphere to minimize surface reoxidation and preserve the chemical states established during sensing. The shaded components represent the Ni $2p_{3/2}$ and Ni $2p_{1/2}$ spin–orbit doublets assigned to $Ni^{0}$/reduced Ni, $Ni^{2+}$, and $Ni^{3+}$, together with the associated shake-up satellites. Identical colors represent the spin–orbit components of each chemical state, while the dashed line denotes the Shirley background. The inset summarizes the relative concentrations of $Ni^{0}$/reduced Ni (35.3 at.%), $Ni^{2+}$ (30.2 at.%), and $Ni^{3+}$ (34.4 at.%), revealing pronounced surface redox heterogeneity in the post-test $NiWO_4$ sensing material. **In conjunction with the SEM-EDS observations (see Figure 15), the $Ni^{3+}$ population is associated with charge compensation in the Ni-deficient $NiWO_4$ grains, whereas the $Ni^{0}$/reduced Ni population is attributed to the segregated, faceted Ni-rich secondary crystallites.** These complementary findings suggest coupled Ni redistribution, cation-vacancy formation, and surface redox reconstruction during prolonged high-temperature $SO_2$ sensing

The $Ni^{2+}$ $2p_{3/2}$ position near 853.7 eV is consistent with reported NiO-like $Ni^{2+}$ environments, for which values close to 853.8-854.0 eV are commonly observed. The higher-binding-energy component (856.17 eV) is therefore reasonably assigned to a more oxidized Ni environment, $Ni^{3+}$. The pronounced satellite structure is also consistent with the strongly correlated electronic structure characteristic of oxidized Ni species and supports separation of satellite intensity from the principal oxidation-state doublets rather than incorporating it into the chemical-state areas. The relative areas obtained from the fit are summarized in **Table 2.** Excluding the separately fitted satellite contributions and the background, the state distribution corresponds to approximately 35.3% $Ni^{0}$/strongly reduced Ni-like contribution, 30.2% $Ni^{2+}$, and 34.4% $Ni^{3+}$ contribution. The comparable magnitudes of the $Ni^{0}$, $Ni^{+2}$, and $Ni^{3+}$ components indicate that the post-test Ni surface is chemically heterogeneous. The coexistence of reduced and oxidized Ni environments is relevant to the $SO_2$ response of $NiWO_4$ at 600 °C. A reduced Ni contribution indicates that electron-rich Ni sites are accessible within the post-test surface, whereas the simultaneous presence of $Ni^{2+}$ and a higher-binding-energy oxidized component demonstrates substantial redox flexibility of the Ni sublattice. Such chemical heterogeneity can facilitate coupling between oxygen exchange, Ni-centered charge redistribution, and resistance modulation during $SO_2$ exposure. In this framework, changes in oxygen coordination and local defect populations may shift the relative populations of reduced and oxidized Ni centers and thereby modify charge transport through the sensing layer.

**Table 2.** Ni 2p XPS full-envelope fitting parameters and relative chemical-state contributions of the post-test $NiWO_4$ microsensor following high-temperature $SO_2$ sensing at 600 °C. The fitting parameters include the Ni $2p_{3/2}$ and Ni $2p_{1/2}$ binding energies, spin–orbit separations, full widths at half maximum (FWHM), and relative contributions of $Ni^{0}$/strongly reduced Ni, $Ni^{2+}$, and $Ni^{3+}$-associated environments. The relative chemical-state fractions were calculated from the integrated areas of the principal spin–orbit doublets, excluding the separately fitted shake-up satellite contributions and background.

| Chemical-state assignment | Ni $2p_{3/2}$ (eV) | Ni $2p_{1/2}$ (eV) | Spin–orbit separation (eV) | FWHM (eV) | Ni chemical-state fraction (at. %) |
| --- | --- | --- | --- | --- | --- |
| **$Ni^{0}$ / strongly reduced Ni** | 852.36 | 869.46 | 17.10 | 1.23 | 35.3 |
| **$Ni^{2+}$** | 853.70 | 871.40 | 17.70 | 2.60 | 30.2 |
| **$Ni^{3+}$** | 856.17 | 873.96 | 17.80 | 2.60 | 34.4 |
| **Shake-up satellite, $2p_{3/2}$ branch** | 860.80 | NA | NA | 5.80 | NA |
| **Shake-up satellite, $2p_{1/2}$ branch** | NA | 878.86 | NA | 6.00 | NA |

The post-test W 4f spectrum and corresponding component fit are presented in **Figure 14.** The post-test W 4f spectrum of $NiWO_4$ was fitted using W $4f_{7/2}$–W $4f_{5/2}$ doublets assigned to $W^{6+}$, $W^{5+}$, $W^{4+}$, and $W^{0}$/strongly reduced W. For all W chemical states, the spin-orbit separation was constrained within 2.14-2.18 eV, with the optimized common value converging to approximately 2.142 eV. The W $4f_{7/2}$ $4f_{5/2}$ integrated-area ratio was fixed at 4:3, and identical FWHM values were imposed on the two members of each doublet. The $W^0$/strongly reduced contribution was represented using an asymmetric line shape, whereas the oxidized $W^{4+}$, $W^{5+}$, and $W^{6+}$ components were described using symmetric profiles, consistent with established W 4f fitting procedures [88-91]. The W $5p_{3/2}$ contributions were treated separately from the W 4f oxidation-state components to prevent their intensity from being incorrectly incorporated into the $W^{5+}$ and $W^{6+}$ doublets. A reduced/metallic-W-associated W $5p_{3/2}$ contribution was included near 36.1 eV, consistent with its 5.5 eV separation from the low-binding-energy $W^0$ $4f_{7/2}$ state, while an oxidized-W $5p_{3/2}$ contribution was included near 40.8 eV.

**Table 3** summarizes the XPS fitting parameters and chemical-state assignments of the W 4f spectrum. The fitted W $4f_{7/2}$ components are centered at approximately 35.29 eV for $W^{6+}$, 33.93 eV for $W^{5+}$, 32.40 eV for $W^{4+}$, and 30.61 eV for $W^0$/strongly reduced W. These positions follow the expected shift of the W 4f envelope toward lower binding energy with progressive tungsten reduction [88-91]. The corresponding W $4f_{5/2}$ components occur at approximately 37.43, 36.07, 34.54, and 32.75 eV, respectively. The $W^{6+}$, accounting for approximately 66.2% of the total W 4f oxidation-state. However, a substantial fraction of tungsten is present in lower-valence or strongly reduced environments. The combined $W^{5+}$, $W^{4+}$, and $W^0$/strongly reduced W contributions account for approximately 33.8% of the fitted W population. Specifically, approximately 3.4% is assigned to $W^{5+}$, 7.7% to $W^{4+}$, and 22.6% to $W^0$/strongly reduced W. Thus, approximately one-third of the post-test tungsten is present in chemically reduced environments relative to the nominal $W^{6+}$ state of stoichiometric $NiWO_4$.

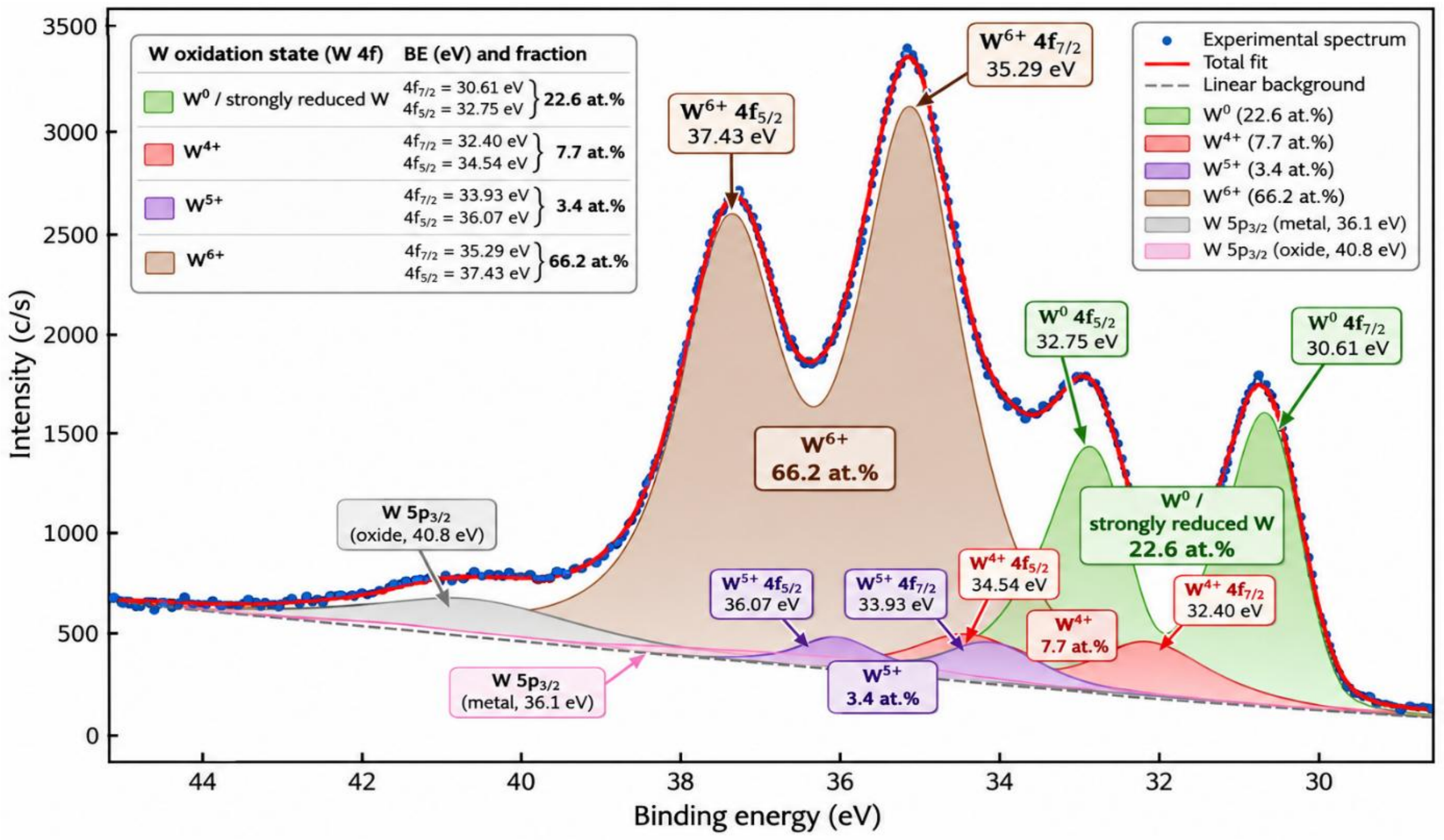

**Figure 14:** Post-test W 4f XPS spectrum of $NiWO_4$ recorded after the high-temperature sensing sequence, with the sensor cooled under $N_2$ to preserve the surface chemical state developed during testing. The spectrum was fitted using physically constrained W $4f_{7/2}$–W $4f_{5/2}$ doublets assigned to $W^0$/strongly reduced W, $W^{4+}$, $W^{5+}$, and $W^{6+}$. For each oxidation state, the spin–orbit separation was constrained to 2.14-2.18 eV, the W $4f_{7/2}$:W $4f_{5/2}$ area ratio was fixed at 4:3, and equal FWHM values were imposed within each doublet. The fit indicates that $W^{6+}$ is the dominant surface tungsten species (66.2%), while the remaining 33.8% corresponds to reduced W environments, consisting of 22.6% $W^0$/strongly reduced W, 7.7% $W^{4+}$, and 3.4% $W^{5+}$.

Previous investigations of reduced $NiWO_4$ similarly demonstrated the coexistence of Ni, W, $WO_2$, $WO_3$, and intermediate reduced-W environments during high-temperature reduction [92,93]. The reduction is therefore distributed across several chemical states rather than being described by a single reduced component. $W^{5+}$ represents a moderately reduced, oxygen-deficient W environment, whereas $W^{4+}$ is consistent with more strongly reduced $WO_x$-like coordination. The substantial low-binding-energy $W^0$/strongly reduced contribution indicates that considerably deeper reduction also occurred in part of the post-test W-containing surface. The coexistence of these states demonstrates pronounced redox heterogeneity within the tungsten sublattice during high-temperature sensing.

**Table 3:** Constrained W 4f oxidation-state analysis of post-test $NiWO_4$.

| Assignment | W $4f_{7/2}$ (eV) | W $4f_{5/2}$ (eV) | ΔSO (eV) | FWHM (eV) | W-state (%) |
|---|---|---|---|---|---|
| **$W^0$ / strongly reduced W** | 30.61 | 32.75 | 2.142 | 1.03 | 22.6 |
| **$W^{4+}$** | 32.40 | 34.54 | 2.142 | 1.70 | 7.7 |
| **$W^{5+}$** | 33.93 | 36.07 | 2.142 | 1.05 | 3.4 |
| **$W^{6+}$** | 35.29 | 37.43 | 2.142 | 1.41 | 66.2 |

**Figure 15** demonstrates pronounced Ni redistribution and surface recrystallization in the post-test $NiWO_4$ sensing material through spatially resolved SEM–EDS analysis. The larger underlying grain **(Spectrum 1)** exhibits a relatively Ni-depleted, W-rich composition, whereas the smaller faceted crystallite **(Spectrum 2)** shows substantial Ni enrichment. Together with **Figure 12**, these observations strongly support outward Ni migration, surface segregation, and recrystallization into Ni-rich secondary particles during high-temperature $SO_2$ exposure. This reconstruction provides a defect-chemical explanation for the $Ni^{3+}$ contribution (34.4% of the fitted Ni chemical-state spectral area) identified by XPS **(Figure 13)**. Ni depletion from the parent oxide can generate negatively charged Ni vacancies, compensated by oxidation of remaining $Ni^{2+}$ to $Ni^{3+}$. Under idealized Ni-centered charge compensation, one doubly negatively charged Ni vacancy corresponds to two $Ni^{3+}$ centers. The continuous 1 vol% $O_2$ supply favors reoxidation, consistent with reported Ni-vacancy-related acceptor states in $NiWO_4$ and Ni-deficient NiO [94,95]. The combined SEM–EDS and XPS findings therefore provide a mechanistic basis for the $NiWO_4$ $SO_2$ sensing sequence discussed in the preceding section, linking surface reconstruction, heterogeneous Ni oxidation states, and interfacial charge transport.

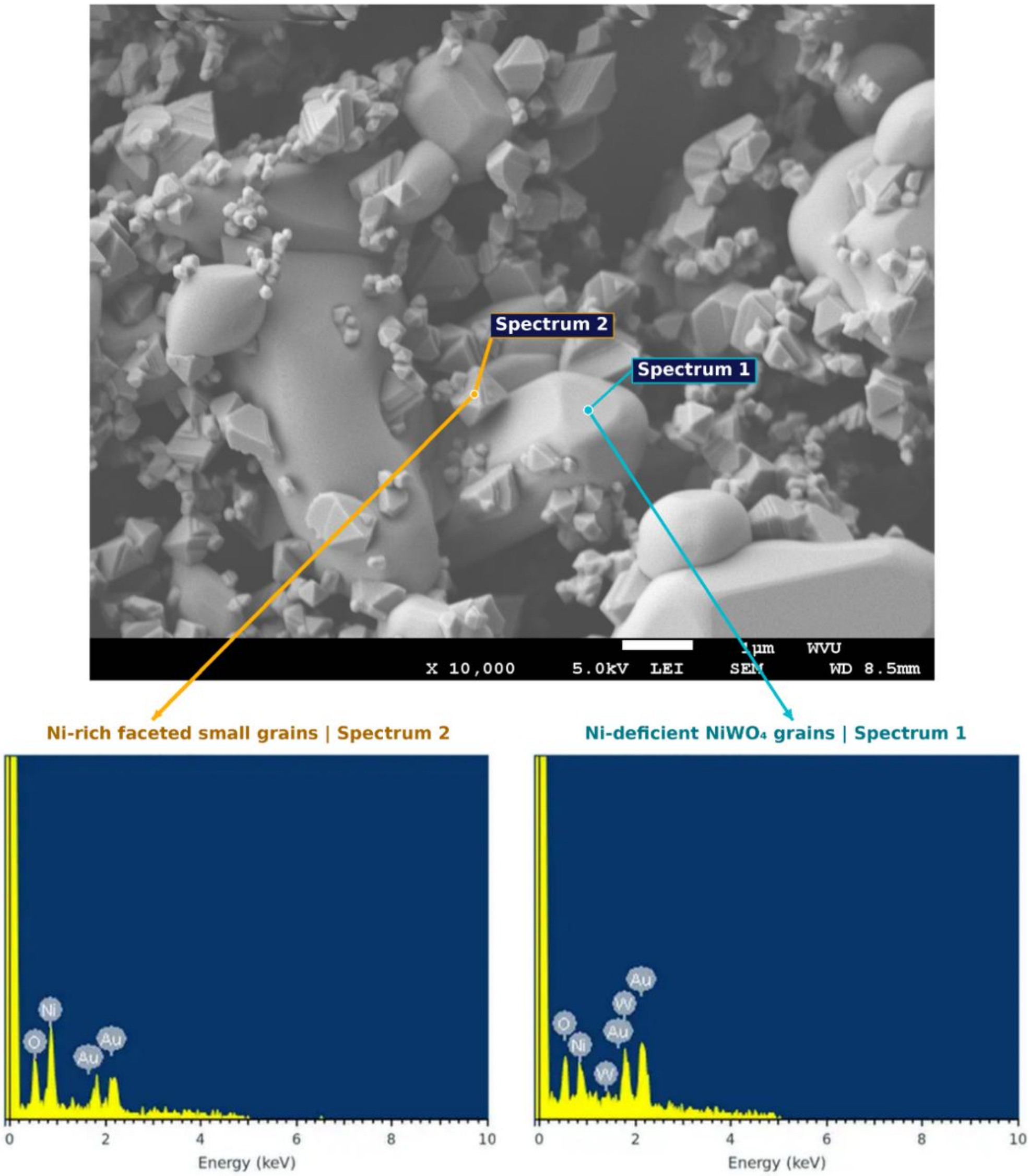

**Figure 15:** Spatially resolved post-test SEM–EDS analysis of $NiWO_4$ following high-temperature $SO_2$ sensing. The SEM image identifies two representative analysis locations: **Spectrum 1,** acquired from a larger underlying grain and **Spectrum 2,** acquired from a small faceted surface crystallite. **Spectrum 2** exhibits a strong Ni contribution, indicating a Ni-rich small-grain region, whereas **Spectrum 1** is associated with the W-containing larger-grain matrix ($NiWO_4$) and shows a weaker Ni contribution. The spatially distinct compositions support redistribution of Ni toward the surface and formation of Ni-enriched crystallites during high-temperature operation. Au signals originate from the conductive coating.

**Figure 16** highlights the pronounced crystallographic faceting of Ni-rich secondary particles formed on the $NiWO_4$-derived sensing material following high-temperature $SO_2$ exposure. The SEM micrographs **(Figures 16-a, -b)** reveal numerous surface crystallites exhibiting triangular projections, sharply defined edges, well-developed planar facets, and stepped surface features. These morphologies are consistent with crystallographically controlled growth influenced by anisotropic surface and interface energies, favoring the development of energetically stable crystal facets. The idealized face-centered-cubic (fcc) Ni octahedral morphology bounded by {111} planes **(Figure 16-a)** and truncated-octahedral morphology incorporating {111} and {100} **facets (Figure 16-b)** provide geometric comparisons with the experimentally observed crystallites. Previous investigations demonstrated chemical reconstruction of $NiWO_4$ under reducing conditions [93,96], while Kim et al. [97] reported temperature-dependent faceting of supported Ni nanoparticles. Meltzman et al. [98] further demonstrated that Ni equilibrium crystal shapes depend on crystallographic surface-energy anisotropy, oxygen partial pressure, and surface composition. Accordingly, **Figure 16-c** schematically illustrates Ni redistribution, surface nucleation, and subsequent faceted crystal growth within the porous $NiWO_4$-derived matrix. The proposed crystallographic habits also represent morphological comparisons.

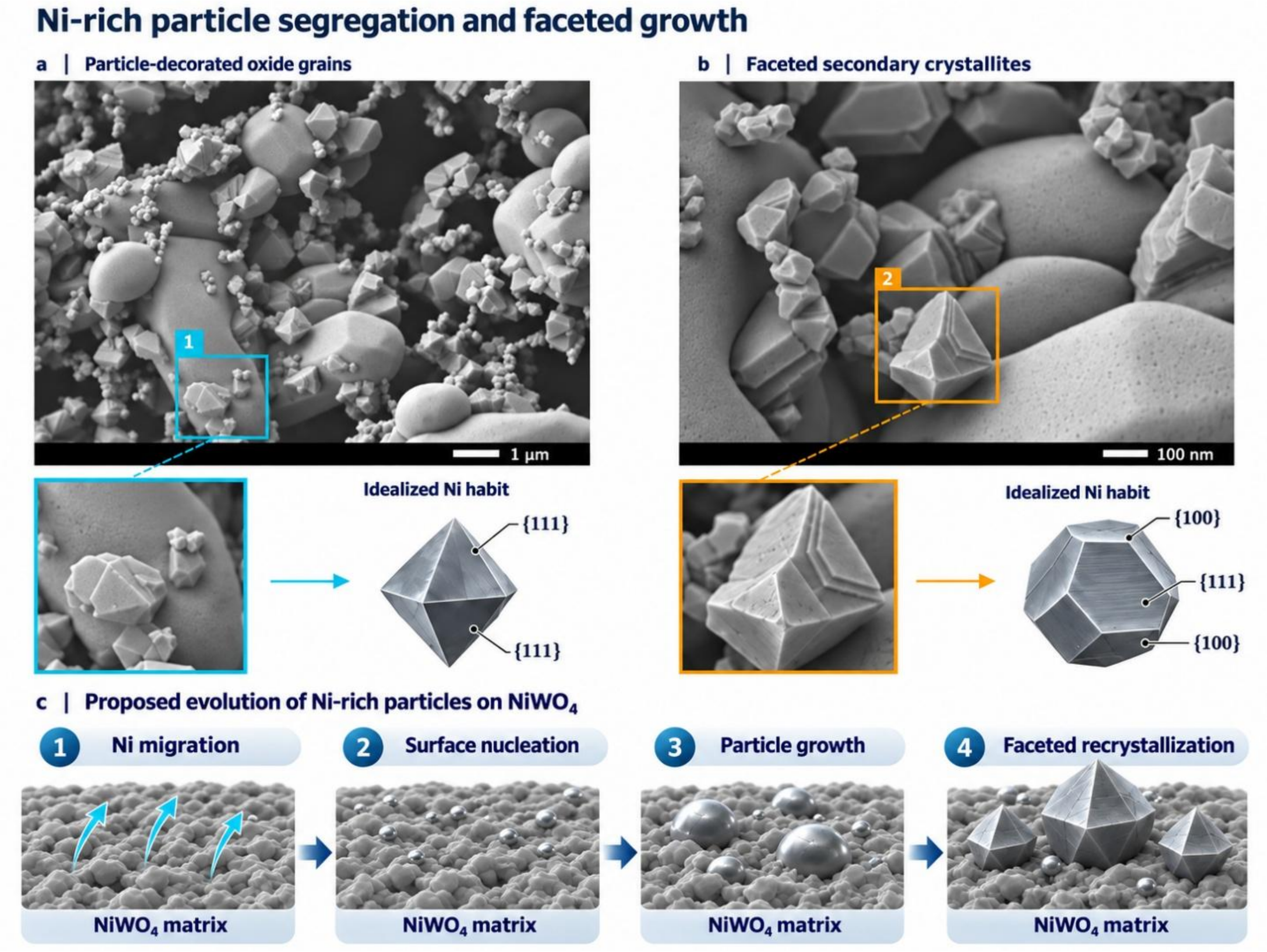

**Figure 16:** Ni-rich particle segregation and faceted growth in the post-test $NiWO_4$ **(a)** SEM micrograph showing larger oxide grains decorated with smaller, faceted secondary crystallites. The turquoise-highlighted particle is displayed in an enlarged inset alongside an idealized octahedral face-centered-cubic (fcc) Ni morphology bounded by {111} facets. **(b)** Higher-magnification SEM image showing planar faces, sharp crystallite edges, and stepped surface features. The orange-highlighted particle is compared with an idealized truncated-octahedral Ni morphology incorporating {111} and {100} facets. **(c)** Proposed evolution of Ni-rich secondary particles through redistribution of Ni-containing species, localized surface nucleation, and subsequent growth and faceting on a granular $NiWO_4$ matrix. Silver-gray particles represent the evolving Ni-rich domains. Panel (c) is schematic and not to scale.

This reconstruction pathway is supported by SEM-EDS analysis (**Figure 15**), which reveals Ni-rich secondary crystallites decorating Ni-depleted underlying $NiWO_4$ grains. Complementary Ni 2p XPS analysis (**Figure 13**) identifies a substantial $Ni^{3+}$ contribution (34.4 at. % of the Ni chemical-state spectrum), consistent with oxidation of remaining $Ni^{2+}$ centers as a possible charge-compensation mechanism associated with Ni depletion and cation-vacancy formation as Ni ions shows substantial phase segregation. Together, these findings support Ni migration-redistribution and accompanying changes in surface redox chemistry during high-temperature operation. The reconstructed Ni-rich surfaces facilitate oxygen chemisorption, dissociation, and rapid oxygen exchange, contributing to the considerably faster initial $SO_2$ response of $NiWO_4$ (approximately 1 min) compared with $MgMoO_4$ (approximately 12 min). This enhanced initial surface reactivity also provides a possible explanation for the similar maximum response magnitudes observed during 5 and 20 min $SO_2$ exposures (**Figure 11-c**), indicating that most of the initial resistance modulation develops within the first few minutes. In contrast, $MgMoO_4$ exhibits more progressive response development during prolonged exposure **(Figure 8-b)**. Thus, Ni redistribution, surface faceting, and associated redox chemistry provide a mechanistic framework for understanding the distinct $SO_2$ sensing kinetics of the two materials.

## Surface Redox Chemistry and $SO_2$ Sensing Kinetics of $NiWO_4$ at 600 °C: Comparison with $MgMoO_4$

At 600 °C, the $NiWO_4$ responds to $SO_2$ with an initial resistance decrease, partial relaxation during continued exposure, and recovery after restoration of the 1 vol% $O_2/N_2$ reference atmosphere (**Figure 11-a**). The comparable initial response times during 5 and 20 min exposures identify a similar early electrical timescale followed by slower evolution within the layer (**Figure 11-b and -c**). These features are interpreted through a coupled mechanism in which $SO_2$ perturbs reactive oxygen populations and cation charge states, while continuous oxygen exchange and interfacial transport determine the subsequent resistance trajectory. The post-test specimen was examined after approximately 7 h of sensing at 600 °C, followed by cooling under $N_2$. SEM-EDS **(Figure 15 and Figure 16)** reveals Ni-rich secondary crystallites decorating Ni-depleted $NiWO_4$ grains, while XPS identifies **(Figure 13)** substantial concentrations of $Ni^{3+}$ (34.4 at.%) and $Ni^0$/reduced Ni (35.3 at.%), together with reduced W species. The outward migration and segregation of Ni generates nickel vacancies within the parent $NiWO_4$ grains, favoring the oxidation of neighboring $Ni^{2+}$ centers to $Ni^{3+}$ as a charge-compensation mechanism. Accordingly, the $Ni^{3+}$ population is attributed primarily to the Ni-deficient $NiWO_4$ grains, whereas the $Ni^0$/reduced Ni contribution is associated with the segregated, faceted Ni-rich secondary crystallites. This interpretation of the combined SEM-EDS and XPS findings suggests coupled cation redistribution, vacancy formation, and spatially heterogeneous redox reconstruction, generating chemically distinct interfaces that may facilitate oxygen activation and charge transfer during high-temperature $SO_2$ sensing.

The chemically reconstructed, nonstoichiometric $NiWO_4$ surface containing catalytically active Ni and reduced W centers, along with defect-associated oxygen sites. Ni depletion and associated cation vacancies, together with oxygen-defect chemistry, enhance oxygen chemisorption, dissociation, and lattice-surface oxygen exchange. These processes provide readily available reactive oxygen species that facilitate rapid surface-mediated $SO_2$ oxidation and electron transfer, producing pronounced resistance changes even during short $SO_2$ pulses of 30, 15, and 7.5 s **(Figure 11-a)**. Remarkably, the 30 s exposure produces a response magnitude approaching those observed during the 5 and 20 min exposures at 2000 ppm $SO_2$, while the shorter pulses also generate substantial sensing signals. The continuous supply of 1 vol% $O_2$ sustains these reactions through rapid oxygen replenishment. This mechanism explains the considerably faster initial response of $NiWO_4$ compared with the more progressively developing response of $MgMoO_4$.

## Defect reactions governing the $SO_2$ resistance response

The sensing mechanism is formulated in Kröger–Vink notation relative to nominal $Ni^{2+}$, $W^{6+}$, and $O^{2-}$ in $NiWO_4$. Here, $O_O^{\times}$ denotes lattice oxygen, $V_O^{\bullet\bullet}$ a doubly positively charged oxygen vacancy, $e^{'}$ an electron, and $h^{\bullet}$ a hole. The symbols $W_W^{\times}$, $W_W^{'}$, and $W_W^{''}$ denote formal $W^{6+}$, $W^{5+}$, and $W^{4+}$ on W sites; $Ni_{Ni}^{\times}$ and $Ni_{Ni}^{\bullet}$ denote $Ni^{2+}$ and $Ni^{3+}$ on Ni sites. The symbol $V_{Ni}^{''}$ denotes a doubly negatively charged nickel vacancy.

Oxygen-vacancy formation is represented by Equation 15, while successive electron localization at W sites is described by Equations 16 and 17:

$$O_O^{\times} \rightleftharpoons V_O^{\bullet\bullet} + \frac{1}{2} O_2(g) + 2e^{'} \qquad \text{Eq. 15}$$

$$W_W^{\times} + e^{'} \rightleftharpoons W_W^{'} \qquad \text{Eq. 16}$$

$$W_W^{'} + e^{'} \rightleftharpoons W_W^{''} \qquad \text{Eq. 17}$$

These reactions couple oxygen deficiency to W-centered reduction. Thermally activated electron transfer between neighboring W sites a and b can be represented by Equation 18:

$$W_{W,a}^{'} + W_{W,b}^{\times} \rightleftharpoons W_{W,a}^{\times} + W_{W,b}^{'} \qquad \text{Eq. 18}$$

Ni-centered hole localization and electron capture provide complementary charge-compensation pathways, as represented by Equations 19 and 20, respectively:

$$Ni_{Ni}^{\times} + h^{\bullet} \rightleftharpoons Ni_{Ni}^{\bullet} \qquad \text{Eq. 19}$$

$$Ni_{Ni}^{\bullet} + e^{'} \rightleftharpoons Ni_{Ni}^{\times} \qquad \text{Eq. 20}$$

The measured n-type-like response reflects the net behavior of the connected sensing layer. This distinction is consistent with Lee et al. [38], who showed that cation-valence modification and polaron-hopping efficiency make separate contributions to transport in modified $NiWO_4$. Changes in local oxidation state can additionally modify surface electronic energies and interparticle barriers [8,72]. Reactive oxygen is supplied by exchanging surface and near-surface populations [15,16]. Vacancy-mediated oxygen motion provides a connection between these regions, as represented by Equation 21:

$$O_{O,a}^{\times} + V_{O,b}^{\bullet\bullet} \rightleftharpoons V_{O,a}^{\bullet\bullet} + O_{O,b}^{\times} \qquad \text{Eq. 21}$$

Here, a and b denote neighboring oxygen-lattice sites. Equation 21 describes an oxygen ion hopping from occupied site a into vacant site b, thereby transferring the vacancy to site a. This process redistributes oxygen without generating additional electronic charge. It allows subsurface oxygen availability to influence surface reactions and is supported as a transport analogy by calculated vacancy migration and lattice oxygen consumption in $WO_3$ [99,100].

At 600 °C, the proposed $SO_2$ sensing mechanism involves dynamically exchanging lattice-associated oxygen within the reconstructed $NiWO_4$ surface. As discussed in our previous investigation of defect-rich $WO_3$ [16], oxygen vacancies and reduced transition-metal centers facilitate oxygen adsorption, dissociation, and reversible incorporation into the oxide oxygen sublattice. In the present $NiWO_4$ system, the faceted Ni-rich secondary crystallites are proposed to provide catalytically active surface regions for oxygen activation and $SO_2$ interaction, while $Ni^{3+}$ centers, oxygen defects, and reduced W states contribute to the associated redox chemistry.

Accordingly, $SO_2$ oxidation through consumption of reactive lattice oxygen, accompanied by oxygen-vacancy formation and electron release, is represented by Equation 22:

$$SO_2(g) + O_O^{\times} \rightarrow SO_3(g) + V_O^{\bullet\bullet} + 2e' \qquad \text{Eq. 22}$$

The associated electron transfer can be expressed through W-centered charge compensation involving reduction of $W^{6+}$ to $W^{5+}$, as represented by Equation 23:

$$SO_2(g) + O_O^{\times} + 2W_W^{\times} \rightarrow SO_3(g) + V_O^{\bullet\bullet} + 2W_W' \qquad \text{Eq. 23}$$

Alternatively, the two electrons can be accommodated through formal reduction of $W^{6+}$ to $W^{4+}$, as represented by Equation 24:

$$SO_2(g) + O_O^{\times} + W_W^{\times} \rightarrow SO_3(g) + V_O^{\bullet\bullet} + W_W'' \qquad \text{Eq. 24}$$

Equations 22-24 describe alternative electronic representations of the same proposed oxygen-transfer event, rather than consecutive reactions. The Ni-rich crystallites are proposed to accelerate surface oxygen activation and $SO_2$ oxidation, while W-centered redox processes accommodate the associated electron transfer. Together with $Ni^{3+}$-related defect chemistry and the formation of Ni-rich/$NiWO_4$ interfaces, these processes provide a mechanistic explanation for the rapid resistance decrease and substantial sensing signals observed even during short $SO_2$ exposures. This behavior contrasts with the progressively developing response of $MgMoO_4$.

### Dynamic oxygen replenishment and resistance recovery

The continuous 1 vol% $O_2$ supply replenishes oxygen vacancies and promotes W reoxidation during $SO_2$ exposure and subsequent recovery. Oxygen-vacancy filling and its equivalent W-centered representation are given by Equations 25 and 26, respectively:

$$\frac{1}{2}O_2(g) + V_O^{\bullet\bullet} + 2e' \rightarrow O_O^{\times} \qquad \text{Eq. 25}$$

$$\frac{1}{2}O_2(g) + V_O^{\bullet\bullet} + 2W_W' \rightarrow O_O^{\times} + 2W_W^{\times} \qquad \text{Eq. 26}$$

Reconstructed Ni-rich surfaces are proposed to facilitate oxygen adsorption and dissociation, followed by incorporation into the dynamically exchanging oxygen sublattice. Using * to denote an available surface adsorption site, dissociative oxygen chemisorption is represented by Equation 27, oxygen incorporation by Equation 28, and direct $SO_2$ oxidation by chemisorbed oxygen by Equation 29:

$$\frac{1}{2}O_2(g) + * + e' \rightleftharpoons O_{ads}^{-} \qquad \text{Eq. 27}$$

$$O_{ads}^{-} + V_O^{\bullet\bullet} + e' \rightleftharpoons O_O^{\times} + * \qquad \text{Eq. 28}$$

$$SO_2(g) + O^{-}_{ads} \rightarrow SO_3(g) + * + e' \qquad \text{Eq. 29}$$

Equations 27 and 28 describe lattice oxygen replenishment via chemisorbed oxygen, whereas Equation 29 represents direct $SO_2$ oxidation before lattice incorporation. These competing pathways establish dynamic exchange between adsorbed and lattice oxygen populations [15,16].

## Ni redistribution and interfacial oxygen activation

Ni-rich crystallites introduce reactive interfaces into the dynamic oxygen-exchange and dissociative adsorption mechanism. Previous investigations demonstrated $NiWO_4$ reconstruction under reducing conditions [83], including $Ni/WO_x$ formation [73] and redox cycling [93]. Related exsolution studies connect cation redistribution to particle formation and surface oxygen-release kinetics [84,85]. Vacancy-mediated Ni migration between neighboring nickel sites a and b is represented by Equation 30:

$$Ni^{\times}_{Ni,a} + V''_{Ni,b} \rightleftharpoons V''_{Ni,a} + Ni^{\times}_{Ni,b} \qquad \text{Eq. 30}$$

The outward redistribution and segregation of Ni generates nickel vacancies within the parent $NiWO_4$ grains. Oxidation of two neighboring $Ni^{2+}$ centers to $Ni^{3+}$, as described by Equation 19, can compensate the effective negative charge of one nickel vacancy. This provides a defect-chemical interpretation connecting the Ni-deficient grains and faceted Ni-rich crystallites observed by SEM–EDS with the substantial $Ni^{3+}$ (34.4 at.%) and $Ni^0$/reduced Ni (35.3 at.%) relative chemical-state concentrations determined by XPS. (Figure 13). $Ni^{3+}$ is thus proposed to be associated primarily with the Ni-deficient oxide, whereas reduced Ni is associated with the segregated Ni-rich crystallites. Oxygen vacancies may provide an additional charge-compensation pathway.

At reconstructed Ni-rich regions, electron-rich, reduced Ni surface sites are proposed to facilitate $O_2$ adsorption and subsequent dissociation through electron transfer. Molecular oxygen adsorption at Ni-rich surface sites is represented by Equation 31:

$$O_2(g) + *_{Ni} \rightleftharpoons O_{2,ads–Ni} \qquad \text{Eq. 31}$$

Subsequent Ni-assisted oxygen dissociation and electron trapping are represented by Equation 32:

$$O_{2,ads–Ni} + *_{Ni} + 2e' \rightleftharpoons 2O^{-}_{ads–Ni} \qquad \text{Eq. 32}$$

Here, $*_{Ni}$ denotes an available Ni-rich surface adsorption site, and $O_{2,ads–Ni}$ represents a transient molecular oxygen adsorbate. Equations 31 and 32 describe oxygen adsorption and dissociative activation at electron-rich Ni surface sites, consistent with the dynamic oxygen exchange introduced in Equations 27 and 28. The Ni-rich faceted secondary crystallites identified by SEM–EDS, together with the substantial $Ni^0$/reduced Ni concentration (35.3 at.%) determined by XPS, support the proposed catalytic role of these reconstructed surface regions in oxygen activation. $O_2$ dissociation on metallic Ni(111) [101], oxygen uptake at vacancies in $WO_3$ [100], and oxygen activation in Ni-modified $WO_3$ [91] provide complementary precedents. At Ni-rich/Ni-deficient $NiWO_4$ interfaces, activated oxygen can participate directly in $SO_2$ oxidation or incorporate into available oxygen vacancies, coupling catalytic oxygen activation with dynamic lattice oxygen replenishment and rapid electrical resistance modulation.

## Integrated Interpretation of $SO_2$ Response and Recovery for $NiWO_4$

The rapid initial resistance decrease and subsequent partial relaxation of $NiWO_4$ are interpreted in terms of competing surface reactions and oxygen-exchange processes with different kinetics. Upon $SO_2$ introduction, consumption of reactive surface and lattice oxygen alters transition-metal charge states, carrier concentrations, and interfacial potential barriers, producing an immediate conductance increase. Simultaneously, continuous oxygen adsorption, dissociation, and lattice incorporation promote oxygen replenishment, partially counteracting the initial resistance decrease during sustained $SO_2$ exposure **(Figure 11-b and -c)**. Following $SO_2$ removal, reoxygenation and W reoxidation restore the resistance toward its reference value. The comparable maximum response magnitudes during 5 and 20 min exposures, together with the pronounced signals recorded during 30, 15, and 7.5 s pulses **(Figure 11-a and -c)**, indicate rapid activation of an established network of reactive sites. The reconstructed Ni-rich surfaces are proposed to promote oxygen activation, while oxygen-deficient W-O environments facilitate lattice incorporation and charge transfer. The $Ni^{3+}$ contribution identified by XPS is consistent with Ni-vacancy-related charge compensation in the reconstructed oxide. Together, these processes connect dynamic oxygen exchange, cation redistribution, and interfacial charge transfer to the distinctive response kinetics of $NiWO_4$ compared with $MgMoO_4$. **Table 4** summarizes the experimental observations and corresponding mechanistic pathways.

**Table 4.** Relationships between dynamic oxygen exchange, cation redox chemistry, and reconstructed interfaces in the proposed $NiWO_4$ $SO_2$ sensing mechanism at 600 °C.

| Sensing feature | Relevant equations | Mechanistic interpretation |
| --- | --- | --- |
| Initial resistance decrease | 16-20, 22-24, 29 | $SO_2$ consumes reactive oxygen, while W-centered electron transfer and interfacial charge redistribution increase conductance. |
| Partial relaxation during $SO_2$ exposure | 21, 25-29 | Continuous oxygen replenishment partially counteracts $SO_2$-induced reduction and modifies local charge distributions. |
| Recovery in 1 vol% $O_2/N_2$ | 25-28 | Oxygen adsorption, vacancy filling, and W reoxidation restore interfacial barriers and resistance toward the reference state. |
| Rapid response during short and prolonged exposures | 22-24, 29, 31, 32 | Rapid oxygen activation and surface reaction produce substantial resistance modulation before slower equilibration processes develop. |
| Ni-rich secondary crystallites and $Ni^{3+}$ states | 19, 20, 30-32 | Ni redistribution generates compositionally distinct interfaces; Ni-vacancy-related charge compensation provides a framework for $Ni^{3+}$ formation [73,83–85,93–95]. |
| Reduced W and oxygen-defect sites | 15-18, 22-28 | Reduced W environments and oxygen vacancies support oxygen uptake, lattice incorporation, and electronic charge transfer [16,100]. |

| Sensing feature | Relevant equations | Mechanistic interpretation |
| --- | --- | --- |
| Ni-rich/$NiWO_4$ interfaces | 27, 28, 31, 32 | Electron-rich, reduced Ni surface sites facilitate $O_2$ adsorption and dissociation, coupling catalytic oxygen activation to the dynamically exchanging lattice oxygen reservoir [91,101]. |

# 4. Conclusions

Magnesium molybdate ($MgMoO_4$) and nickel tungstate ($NiWO_4$) chemiresistive microsensors were successfully fabricated on alumina substrates using photolithographically patterned, sputtered Pt–Zr-based interdigitated thin films electrodes and sacrificial-mold microcasting. The 1.5 × 0.6 mm active sensing region, 21.6 µm interfinger spacing, and 50 µm mold depth provided a compact architecture for integrating particulate oxide sensing layers. $MgMoO_4$ was synthesized hydrothermally, while X-ray diffraction confirmed the crystalline phases of both sensing materials.

At 600 °C in 1 vol% $O_2/N_2$, both microsensors exhibited n-type resistance responses toward 500-2000 ppm $SO_2$, although their sensing kinetics differed considerably. $MgMoO_4$ displayed progressively increasing response magnitudes during prolonged exposure, whereas $NiWO_4$ exhibited a rapid initial resistance decrease followed by partial relaxation. At 2000 ppm $SO_2$, $NiWO_4$ reached a maximum resistance change approaching 8%, subsequently relaxing toward approximately 6%. The 90% response times were approximately 12 min for $MgMoO_4$ and 1 min for $NiWO_4$, with corresponding recovery times of 15 and 12 min, respectively. Notably for $NiWO_4$, 5 and 20 min exposures produced comparable maximum response magnitudes, while pronounced sensing signals persisted during short $SO_2$ pulses of 30, 15, and 7.5 s.

Post-test SEM revealed substantial grain growth, and microstructural coarsening without densification. Both materials retained open particulate architectures with intergranular pathways favorable for gas accessibility and electrical connectivity. $MgMoO_4$ developed coarsened, partially faceted grains with interconnected contacts, whereas $NiWO_4$ exhibited larger grains decorated with smaller faceted secondary crystallites. SEM-EDS demonstrated pronounced Ni enrichment within these crystallites relative to the Ni-depleted underlying $NiWO_4$ grains, supporting outward Ni redistribution, surface segregation, and faceted recrystallization during high-temperature exposure.

Post-test XPS provided further evidence of heterogeneous oxidation states and redox-active surface environments. $MgMoO_4$ exhibited dominant $Mo^{6+}$ (67.5%) and a lower-binding-energy $Mo^{5+}$-associated contribution (32.5%). In $NiWO_4$, the fitted Ni chemical-state contributions comprised $Ni^0$/strongly reduced Ni (35.3%), $Ni^{2+}$ (30.2%), and $Ni^{3+}$ (34.4%), while $W^{6+}$ (66.2%) coexisted with $W^{5+}$ (3.4%), $W^{4+}$ (7.7%), and $W^0$/strongly reduced W (22.6%). These findings establish substantial post-test chemical-state heterogeneity. The $Ni^{3+}$ contribution is consistent with a proposed Ni-vacancy-mediated charge-compensation mechanism accompanying Ni redistribution.

The proposed $SO_2$ sensing mechanisms involve dynamic exchange between chemisorbed and lattice-associated oxygen, oxygen-vacancy formation, and transition-metal redox processes that modify carrier concentrations and intergranular potential barriers. For $MgMoO_4$, reactive oxygen consumption and $Mo^{6+}/Mo^{5+}$ redox chemistry provide a framework for interpreting its progressively developing response and relatively slow recovery. In contrast, the reconstructed $NiWO_4$-derived surface contains Ni-rich secondary crystallites and heterogeneous W-O environments that provide complementary pathways for oxygen activation and exchange. Electron-rich, reduced Ni surface sites are proposed to facilitate $O_2$ adsorption and dissociation, while oxygen-deficient W-O regions promote oxygen incorporation and W-centered charge transfer. Surface-mediated $SO_2$ oxidation through reactive adsorbed and lattice oxygen releases electronic charge, producing the observed resistance decrease. Continuous oxygen replenishment and cation reoxidation contribute to subsequent recovery. The enhanced oxygen-exchange activity of the reconstructed $NiWO_4$ surface provides a mechanistic explanation for its rapid initial response and comparable maximum response magnitudes during short and prolonged $SO_2$ exposures.

This study demonstrates that high-temperature $SO_2$ sensing performance is strongly influenced by surface reconstruction, dynamic oxygen-exchange chemistry, and the formation of catalytically and electrically active interfaces. The contrasting behaviors of $MgMoO_4$ and $NiWO_4$ reveal distinct sensing mechanisms, highlighting the potential of refractory molybdates and tungstates for compact, high-temperature $SO_2$ monitoring systems.

**Author Contributions:** E.C. performed the experimental investigations, materials synthesis, microsensor fabrication, structural and surface-chemical characterization, electrical sensing measurements, data analysis, interpretation of results, and preparation of the manuscript. E.M.S. supervised the experimental research and provided scientific guidance. Both authors have read and approved the final version of the manuscript and agreed to its submission for publication.

**Funding:** This research was funded by the U.S. Department of Energy through the University Coal Research (UCR) Program under Contract No. DE-FE0003872.

**Acknowledgments:** The authors acknowledge the use of the West Virginia University (WVU) Shared Research Facilities and gratefully acknowledge Dr. K. Brown, Dr. W. Ding, and Harley Hart for their technical assistance and support during the experimental investigations.

**Conflicts of Interest:** The authors declare no conflicts of interest.